\RequirePackage{fix-cm}
\documentclass[onecolumn]{svjour3}
\smartqed
\usepackage[T1]{fontenc}
\usepackage[utf8]{inputenc}
\usepackage{amsmath,amssymb,mathtools,bm}
\usepackage{graphicx,booktabs,braket}
\usepackage{xcolor}
\usepackage{tikz}
\usetikzlibrary{arrows.meta}
\definecolor{Xblue}{RGB}{31,119,180}
\definecolor{Yred}{RGB}{214,39,40}
\definecolor{Rootorange}{RGB}{255,127,14}
\usepackage[hidelinks]{hyperref}
\graphicspath{{figures/}}
\newcommand{\jj}{\mathcal{J}}
\newcommand{\Id}{\mathbb{I}}
\newcommand{\hc}{\mathrm{H.c.}}
\newcommand{\Favg}{\overline{\mathcal F}}
\journalname{Quantum Information Processing}
\begin{document}

\title{Stroboscopic revivals in continuous-time quantum walks with modulated phases on star graphs}
\titlerunning{Stroboscopic revivals in CTQWs with modulated phases on star graphs}

\author{Pablo G. M. Dantas \and Rafael Vieira \and Edgard P. M. Amorim}
\authorrunning{P. G. M. Dantas et al.}
\institute{P. G. M. Dantas \and R. Vieira \and E. P. M. Amorim \at
Departamento de F\'isica, Universidade do Estado de Santa Catarina, Joinville, SC 89219-710, Brazil\\
\email{edgard.amorim@udesc.br}}

\date{Received: date / Accepted: date}
\maketitle

\begin{abstract}
We investigate dynamical confinement and periodic recovery of quantum states in continuous-time quantum walks on one-dimensional chains and extended star graphs with time-dependent hopping phases. A unitary transformation to a rotating frame establishes the equivalence with a static Wannier--Stark Hamiltonian, relating bounded spreading and state revivals to Bloch oscillations. We extend this mechanism to stars with an arbitrary number of arms divided into two groups with opposite phase orientations. An exact weighted reduction maps the hub-accessible sector onto a bilateral chain whose hub return probability is independent of the number of arms at fixed central coupling norms, even for finite networks. Matching both norms to the internal hopping strength makes the effective chain uniform. In the infinite-arm-length limit, the analytical Bessel solution gives perfect stroboscopic revivals of every state in the hub-accessible sector. For finite arms, numerical results suggest the empirical condition \(\omega\gtrsim 5J_0/(N\hbar)\) for high one-period hub return probability, where \(N\) is the arm length and \(J_0\) the internal hopping energy; residual phase errors can accumulate over multiple periods. Opposite phase orientations remove the junction boundary from the effective dynamics. Static central-coupling errors preserve the weighted reduction, allowing exact collective compensation; increasing arm multiplicity suppresses random fluctuations, but a systematic mismatch can persist unless the couplings are normalized. We further characterize coherent recovery of an arbitrary qubit and its intermediate distribution over the branches, including a logical multipartite single-excitation encoding. These results provide a mechanism for controlled spreading and coherent state retrieval in branched quantum networks.
\end{abstract}

\section{Introduction}\label{sec:intro}
Quantum walks are the quantum counterparts of classical random walks and are commonly formulated in discrete time (DTQWs) \cite{Aha93,Kem03} or continuous time (CTQWs) \cite{Far98,Chi02}. In the usual coined DTQW, a unitary coin operation is followed by a coin-dependent translation; in a CTQW, a graph Hamiltonian generates the continuous evolution. In both formulations, interference between different paths can lead to ballistic rather than diffusive spreading on a homogeneous line. Quantum walks underlie several quantum algorithms, including spatial search \cite{Chi02,Chi04}, and can provide a route to universal quantum computation \cite{Chi09}. In the continuous-time formulation, evolution is generated by a tight-binding Hamiltonian defined on a graph, and the same formalism describes the coherent transport of excitations in complex networks \cite{Mul11}. Surveys of quantum walks and their applications can be found in Refs.~\cite{Kem03,Ven12,Kad21}. CTQWs have also been implemented using light in coupled waveguide arrays, including correlated photon pairs \cite{Per08,Per10}.

Besides controlling the spreading of quantum walks, recovering a state after a prescribed evolution is of fundamental and practical interest for coherent information processing. The literature on DTQWs includes recurrence and the quantum P\'olya number \cite{Ste08}, periodic or quasiperiodic motion in electric quantum walks \cite{Woj04,Gen13,Ced13}, and revivals obtained through time-dependent coins \cite{Xue15,Ced16}. Periodic restoration of the joint walker--coin state has been demonstrated on small cycles \cite{Bia17}, and protocols based on interventions in the coin degree of freedom have been proposed and experimentally implemented to recover unknown quantum states \cite{Jay22,Huo25}. Complementary strategies based on quantum corralling and the engineering of delocalized initial states have also been explored for coherent confinement, state transfer, and subsequent quantum state recovery \cite{Vie21,Eng24}. In a particularly relevant one-dimensional DTQW, Sajid \emph{et al.} \cite{Saj21} investigated phase shifts that depend on both the step and the internal spin state. For the standard coined walk they reported regular recurrences of the position distribution for rational phase increments (in units of $2\pi$), and irregular partial recurrences with localization for irrational increments. In their split-step setting the coin parameters provide additional control of spreading, revivals and localization. They also investigated the degradation of recurrence under phase noise, an imperfection distinct from the static hopping-amplitude errors studied here. These studies show that phase engineering can produce recurrent walk dynamics. However, a return of the position distribution, or recurrence quantified by return probabilities, must be distinguished from recovery of the full quantum state, including its relative phases. In a discrete-time protocol, periodicity of the step operator alone does not ensure that the product over one period is the identity. For CTQWs, related questions of graph periodicity and fractional revival have been studied in terms of the spectrum of static graph Hamiltonians \cite{God11,Chan19}. Here we examine a complementary mechanism for stroboscopic state recovery in a continuously driven, branched network.

Coupled spin chains are natural candidates for connecting qubits in quantum information processors \cite{Nie00}. In the single-excitation subspace, the XX Hamiltonian reduces exactly to a CTQW. In this setting, Bose proposed using a chain with fixed couplings as a quantum communication channel \cite{Bos03,Bos07}. The drawback of uniform couplings is dispersion: a localized wave packet broadens as it propagates along the chain, which can impair the transfer fidelity as its length increases \cite{Bos03,Osb04}. Well-known solutions to this problem include engineering nonuniform couplings so that the relevant spectrum becomes commensurate and the state is reconstructed at a prescribed time \cite{Chr04,Chr05,Yun05,Kar05,Kay10}, adjusting only the end couplings \cite{Apo12}, and using external controls such as periodic drives \cite{Sha18,Vie26P}. Engineered branching networks also support quantum routing \cite{Pem11}, and state transfer has been formulated directly in terms of coined walks \cite{Kur11}. Coupling engineering, however, comes at a cost: fabrication errors can degrade transfer, and robustness depends on the chosen coupling distribution \cite{DeC05,Zwi11}. Our objective differs from conventional end-to-end transfer: we seek to retrieve an initially encoded state at a junction after allowing the excitation to spread coherently through the network.

A different mechanism for limiting dispersion has its roots in the early quantum theory of solids. A particle on a periodic lattice subjected to a constant force does not accelerate indefinitely within a single isolated band; it undergoes Bloch oscillations \cite{Blo29}. The associated Wannier--Stark ladder consists of equally spaced energy levels \cite{Wan60,Har04,Har24}. Interband tunneling, relevant to field-induced breakdown \cite{Zen34}, is outside this single-band tight-binding description. The wave packet undergoes bounded motion and periodically returns to its initial configuration in the infinite uniform lattice. Bloch oscillations have been observed in semiconductor superlattices \cite{Dek95}, in cold atoms in optical lattices \cite{Ben96}, and in coupled waveguide arrays \cite{Per99,Mor99}, including experiments with correlated photons \cite{Bro10,Cor13}. Periodic driving can also produce super-Bloch oscillations \cite{Hal10} and, in other parameter regimes, dynamical localization \cite{Dun86}, observed in periodically curved waveguide arrays \cite{Lon06}. Bloch oscillations have been proposed as a resource for quantum state transfer \cite{Tam16}.

To obtain the effect considered here, it is not necessary to apply a potential directly to the lattice sites. A time-dependent phase in the hopping amplitudes acts as a vector potential, whose time variation generates an effective electric field \cite{Dal11,Gol14}. This idea underlies synthetic gauge fields for photons generated through dynamic modulation \cite{Fan12,Yua18}; related electric fields have been used to observe Bloch oscillations and revivals in photonic walks in two-dimensional synthetic space \cite{Cha20}. In cold atoms, complex hopping amplitudes can be engineered through periodic modulation of optical lattices and laser-assisted tunneling \cite{Str12,Aid13,Miy13}, within the broader framework of driven quantum systems and Floquet engineering \cite{Gol14,Gri98,Eck17}. Walks involving both static and harmonic phases have also been investigated, exhibiting Bloch-like superoscillations and unidirectional motion \cite{Bua21}. Time-dependent protocols involving complex hopping defects have also been employed to enhance the spreading of delocalized states in CTQWs through a Parrondo-type mechanism \cite{Cor26P}. On an infinite linear chain, a uniformly winding hopping phase is gauge-equivalent to a static Wannier--Stark Hamiltonian, and exact revivals at each modulation period follow from this equivalence. Unlike the DTQW protocols discussed above, the phase increment here is continuous in time: there is no commensurability requirement involving a discrete step duration.

The situation changes when the network is no longer a chain. Star graphs are among the simplest networks with a branching point and provide building blocks for more complex structures. CTQWs on ordinary star graphs admit analytical solutions \cite{Xu09,Sal09}. Revivals and localization in continuous-time quantum walks on star graphs have also been investigated in the presence of a quadratic perturbation of the graph Laplacian \cite{Can20}, providing a complementary approach to the control of recurrent dynamics. Symmetry and invariant-subspace techniques allow the dynamics to be reduced to effective chains, both in perfect state transfer \cite{Chr05,Pem11} and in the study of quantum walks on non-regular graphs \cite{Nov15}. Complex hopping phases can break time-reversal symmetry and enable transport control on graphs with loops \cite{Zim13,Lu16,Pau26}; on a tree, static phases at fixed hopping magnitudes can instead be gauged away. In a distinct directed-graph construction, transport between the two partitions of a bipartite graph, including a star, can be suppressed by changing a phase-dependent Hamiltonian parameter \cite{Tod16}. External fields applied independently to the arms have been used to guide wave packets into a chosen arm of a quantum star \cite{Yus16}. Edge-weight engineering can control vertex occupation in tree graphs \cite{Vie26}, and disorder-enhanced trapping has been investigated on extended stars with an absorbing site \cite{Yal20}. Local defects can also affect Bloch recurrences on linear lattices \cite{Lon10}. These studies motivate a distinct question: how can one arrange time-dependent hopping phases at a branching point to reproduce the bilateral Bloch dynamics, and hence recover an unknown state at that junction? Neither absorption nor directional transmission is the objective of the present closed-system scheme.

In this work, we address this question. We show that the direct generalization with all phase orientations towards the hub does not generically yield perfect revivals, because the hub acts as a reflecting boundary in the rotating frame. We then divide the arms into two groups with opposite phase orientations and choose the central couplings such that each group's coupling norm equals the internal hopping strength. The resulting invariant collective sector maps exactly onto a bilateral chain, a statement that holds for arbitrary static real central couplings satisfying the norm condition. In the infinite-arm-length limit, its hub return probability is given by the squared Bessel function and its stroboscopic propagator is the identity. The hub return probability is independent of the number of arms in either group even for finite lengths, but exact revivals are not guaranteed for finite arms or for arbitrary states outside the collective sector. We identify an empirical frequency scale for near-perfect recovery, its limitations over many periods, and the robustness against central-coupling errors, distinguishing statistical suppression of fluctuations from exact collective compensation. The same construction enables controlled excitation sharing among branches, an intermediate distributed quantum encoding, and coherent retrieval of an arbitrary hub qubit.

The article is organized as follows. Section~\ref{sec:model} introduces the phase-modulated linear chain, its rotating-frame description, and the distinction between return probability and qubit recovery fidelity. Section~\ref{sec:star} generalizes the model to extended stars and derives the collective reduction, including the dark sectors. Section~\ref{sec:finite} analyzes finite arm lengths and the single-orientation contrast. Section~\ref{sec:disorder} treats coupling imperfections and compensation, and Section~\ref{sec:time} examines long-time recovery. Section~\ref{sec:protocol} discusses distributed encoding and retrieval; Section~\ref{sec:concl} presents our conclusions.

\section{Phase-modulated chain and quantum recovery}\label{sec:model}

We begin by investigating continuous-time quantum walks on a one-dimensional chain with time-dependent hopping phases. By transforming to a rotating frame, we establish the connection with the Wannier--Stark problem and derive the exact dynamics in the infinite-chain limit, identifying the conditions for bounded spreading and periodic revivals. We then extend the description from the recovery of a localized excitation to the coherent recovery of an arbitrary qubit encoded in the vacuum and single-excitation subspaces.

\subsection{Rotating frame and exact infinite-chain dynamics}

Consider a one-dimensional tight-binding chain of \(2N+1\) sites labelled by \(n=-N,\ldots,N\), described in the laboratory frame by the time-dependent Hamiltonian
\begin{equation}\label{eq:lab}
H(t)=\sum_{n=-N}^{N-1}J_{n,n+1}\left(e^{i\omega t}\ket{n}\bra{n+1}+e^{-i\omega t}\ket{n+1}\bra{n}\right),
\end{equation}
where \(\ket n\) denotes a single excitation at site \(n\), \(J_{n,n+1}\) is the real, static nearest-neighbor hopping energy, and \(\omega=2\pi/T>0\) is the angular modulation frequency associated with period \(T\). Hamiltonians with time-dependent hopping phases can arise from the dynamical modulation of neighboring modes, for instance in synthetic photonic lattices \cite{Fan12,Yua18,Cha20} or driven optical lattices \cite{Str12,Eck17}.

The phase \(e^{\pm i\omega t}\) corresponds to a hopping phase angle winding linearly in time, which acts as a vector potential and induces an effective uniform electric field. To eliminate the explicit time dependence of the hopping terms, we pass to an equivalent gauge in which the field appears as a static scalar potential. Define the position operator \(D=\sum_{n=-N}^N n\ket n\bra n\) and the rotating-frame state through \(\ket{\psi(t)}=G(t)\ket{\widetilde\psi(t)}\), where \(\ket{\psi(t)}\) is the laboratory-frame state and
\begin{equation}\label{eq:gauge}
G(t)=\sum_{n=-N}^{N}e^{-in\omega t}\ket{n}\bra{n}=e^{-i\omega tD}.
\end{equation}
Substituting this transformation into the Schr\"odinger equation gives \(i\hbar\partial_t\ket{\widetilde\psi(t)}=\widetilde H\ket{\widetilde\psi(t)}\), governed by
\begin{equation}\label{eq:gaugeH}
\widetilde H=G^\dagger(t)H(t)G(t)-i\hbar G^\dagger(t)\dot G(t).
\end{equation}
By orthonormality of the site states,
\begin{align*}
G^\dagger(t)\ket n\bra{n+1}G(t)&=e^{-i\omega t}\ket n\bra{n+1},\\
G^\dagger(t)\ket{n+1}\bra nG(t)&=e^{i\omega t}\ket{n+1}\bra n,\\
-i\hbar G^\dagger(t)\dot G(t)&=-\hbar\omega D.
\end{align*}
The hopping phases therefore cancel for any real static \(J_{n,n+1}\); the transformed Hamiltonian is time independent. For uniform couplings \(J_{n,n+1}=J_0>0\), introduce the right shift \(S=\sum_{n=-N}^{N-1}\ket{n+1}\bra n\) and its adjoint. The effective static Wannier--Stark Hamiltonian and the laboratory-frame propagator are
\begin{align}
\widetilde H&=J_0(S+S^\dagger)-\hbar\omega D,\label{eq:ws}\\
U(t)&=G(t)e^{-i\widetilde Ht/\hbar}.\label{eq:labU}
\end{align}
Hereafter the linear chain is uniform unless otherwise stated. The integer spectrum of \(D\) implies \(G(mT)=\Id\) for integer \(m\). On the infinite chain, the spectrum of $\widetilde H$
is the Wannier--Stark ladder, with equally spaced
energies $E_m=-m\hbar\omega$, $m\in\mathbb Z$
\cite{Wan60,Har04,Har24}.

We now derive the full time-dependent propagator. On the infinite lattice \(N\to\infty\), \(S\) is unitary, with \(SS^\dagger=S^\dagger S=\Id\), and is diagonal in the quasimomentum basis,
\begin{equation}\label{eq:theta}
\ket\theta=\frac{1}{\sqrt{2\pi}}\sum_{n\in\mathbb Z} e^{in\theta}\ket n,
\qquad \theta\in[-\pi,\pi).
\end{equation}
In this generalized Fourier basis, \(S\ket\theta=e^{-i\theta}\ket\theta\), \(S^\dagger\ket\theta=e^{i\theta}\ket\theta\), and \(D\ket\theta=-i\partial_\theta\ket\theta\). Denoting the quasimomentum multiplication operator by \(\hat\theta\), we have \(S=e^{-i\hat\theta}\) and \(S^\dagger=e^{i\hat\theta}\). We do not invoke a canonical commutator between \(D\) and \(\hat\theta\): multiplication by the angle itself need not preserve the domain of the periodic position operator. Instead we use only the well-defined periodic functions of \(\hat\theta\). Equation~\eqref{eq:ws} then takes the form
\begin{equation}\label{eq:ws_theta}
\widetilde H=2J_0\cos\hat\theta-\hbar\omega D.
\end{equation}

To obtain the evolution operator, write \(\widetilde H=H_0+V\), with \(H_0=-\hbar\omega D\) and \(V=2J_0\cos\hat\theta\). The interaction-picture state is
\begin{equation}
\ket{\psi_I(t)}=e^{iH_0t/\hbar}\ket{\widetilde\psi(t)}
=e^{-i\omega tD}\ket{\widetilde\psi(t)}=\ket{\psi(t)}.
\end{equation}
Thus the interaction picture defined by \(H_0\) coincides with the laboratory frame. Because \(D\) is diagonal in the site basis,
\begin{equation}
G(t)SG^\dagger(t)=e^{-i\omega t}S,\qquad
G(t)S^\dagger G^\dagger(t)=e^{i\omega t}S^\dagger .
\end{equation}
The interaction-picture Hamiltonian becomes
\begin{equation}\label{eq:intH}
H_I(t)=G(t)VG^\dagger(t)=2J_0\cos(\hat\theta+\omega t).
\end{equation}
Since the operators in Eq.~\eqref{eq:intH} commute at different times, all higher-order terms in the Magnus expansion \cite{Mag54} vanish identically. No time ordering is necessary on the infinite uniform chain. Integrating from zero to \(t\),
\begin{equation}\label{eq:Uint}
U_\infty(t)=\exp\left[-\frac{2iJ_0}{\hbar\omega}
\bigl(\sin(\hat\theta+\omega t)-\sin\hat\theta\bigr)\right].
\end{equation}
Define the dimensionless frequency \(q=\hbar\omega/J_0\) and
\begin{equation}\label{eq:z}
z(t)=\frac{4}{q}\sin\frac{\omega t}{2}.
\end{equation}
Using the trigonometric identity for the difference of two sines, Eq.~\eqref{eq:Uint} is equivalently
\begin{equation}\label{eq:Uinf}
U_\infty(t)=\exp[-iz(t)\cos(\hat\theta+\omega t/2)]
=\exp\left[-\frac{iz(t)}{2}
\left(e^{-i\omega t/2}S+e^{i\omega t/2}S^\dagger\right)\right].
\end{equation}
The Jacobi--Anger identity gives the site-basis matrix elements
\begin{equation}\label{eq:bessel}
\bra{n}U_\infty(t)\ket{\ell}
=(-i)^{n-\ell}\jj_{n-\ell}[z(t)]e^{-i(n-\ell)\omega t/2},
\end{equation}
where \(\jj_r\) is the Bessel function of the first kind of order \(r\). At \(t=mT\), the argument \(z(t)\) vanishes and \(\jj_r(0)=\delta_{r,0}\). Consequently,
\begin{equation}\label{eq:infrev}
U_\infty(mT)=\Id,\qquad
a_0(t)=\jj_0[z(t)],\qquad F_\infty(t)=|a_0(t)|^2.
\end{equation}
The stroboscopic identity $U_\infty(mT)=\Id$ holds for any normalized initial one-excitation state on the infinite line, independently of its spatial distribution, and for every $\omega>0$. It is consistent with the equally spaced spectrum of Eq.~\eqref{eq:ws} \cite{Har04,Dun86}.

For an excitation initially localized at the central site, the Bloch oscillations take the form of a breathing motion of the wave packet, with occupation probability \(P_n(t)=|a_n(t)|^2=\jj_n^2[z(t)]\). Because Bessel functions decay rapidly with order beyond their argument, the characteristic front is \(|n|\simeq|z(t)|\), which reaches its maximum \(4J_0/(\hbar\omega)=4/q\) at half the period; the tails beyond this front are not strictly zero. In fact,
\begin{equation}\label{eq:variance}
\operatorname{Var}(n)=\sum_n n^2\jj_n^2[z(t)]=\frac{z(t)^2}{2}
=\frac{8J_0^2}{\hbar^2\omega^2}\sin^2\frac{\omega t}{2}.
\end{equation}
In the regime $\omega t\ll 1$, Eq.~\eqref{eq:variance} reduces to $\operatorname{Var}(n)\simeq 2(J_0t/\hbar)^2$, recovering the conventional ballistic spreading of a CTQW on an infinite uniform chain. This breathing motion suppresses unbounded ballistic spreading, yielding confinement induced by the applied phases rather than nonlinear self-trapping.

\begin{figure}[htbp]
\centering\includegraphics[width=\linewidth]{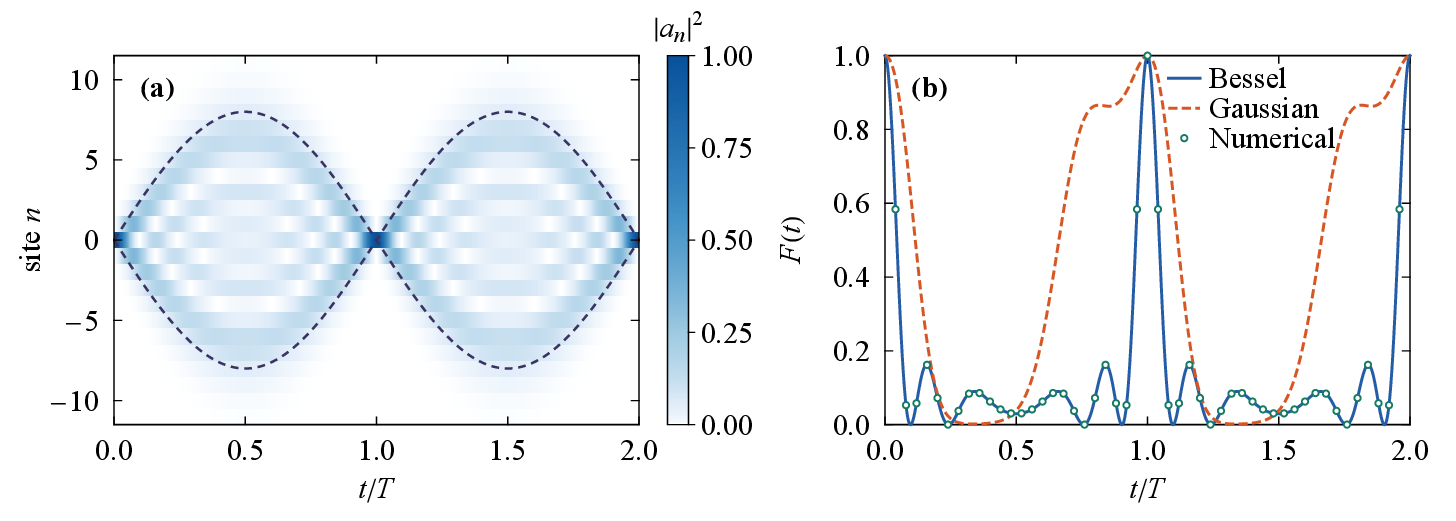}
\caption{Bounded spreading and stroboscopic revivals in a phase-modulated linear chain with $N=60$ and $\hbar\omega=0.5\,J_0$. (a) Site occupation probability $|a_n(t)|^2$ for an excitation initially localized at the central site. A square-root color mapping is employed to enhance the visibility of low-probability regions, while the color bar displays $|a_n(t)|^2$. The dashed lines indicate the characteristic propagation fronts, $|n|=(4J_0/\hbar\omega)|\sin(\omega t/2)|$. (b) Return probability $F(t)$ for an initially localized excitation, obtained by numerical diagonalization of the finite-chain Hamiltonian (circles) and from the analytical infinite-chain expression $\mathcal{J}_0^2[(4J_0/\hbar\omega)\sin(\omega t/2)]$ (solid blue line), Eq.~(\ref{eq:bessel}). The dashed orange line shows the overlap fidelity for an initial Gaussian wave packet proportional to $\exp[-(n-n_0)^2/(2\sigma^2)+ik_0n]$, with $n_0=3$, $\sigma=2$, and $k_0=0.7$. Perfect revivals occur in the infinite-chain limit, whereas the finite chain considered here exhibits near-perfect revivals}
\label{fig:chain}
\end{figure}

For finite open chains the shift is not unitary:
\begin{align}
S^\dagger S&=\Id-\ket{N}\bra{N},&
SS^\dagger&=\Id-\ket{-N}\bra{-N},\\
[S,S^\dagger]&=\ket{N}\bra{N}-\ket{-N}\bra{-N}.\label{eq:comm}
\end{align}
The commutator of two laboratory Hamiltonians is consequently supported at the boundaries, and the exact infinite-chain argument does not apply. When the packet remains sufficiently far from the boundaries, Eq.~\eqref{eq:bessel} is an accurate approximation for a finite time interval. Figure~\ref{fig:chain}(a) illustrates this regime: the initially localized wave packet expands to approximately \(|n|=4/q\) at half the period and refocuses at its origin at \(t=T\). Figure~\ref{fig:chain}(b) shows that a spatially displaced Gaussian packet with nonzero initial quasimomentum is also recovered with near-unit fidelity in the finite chain, as expected from the exact infinite-chain identity, even though its fidelity follows a markedly different evolution during a period. The numerical procedures are described in Appendix~\ref{app:num}.

\subsection{Single-excitation subspace and recovery of an arbitrary qubit}\label{sec:fidelity}

In physical realizations based on coupled spin-\(1/2\) chains \cite{Bos03,Chr04,Kay10}, Eq.~\eqref{eq:lab} is the restriction to the one-excitation subspace of the phase-modulated XX Hamiltonian
\begin{equation}\label{eq:XX}
H_{XX}(t)=\sum_{n=-N}^{N-1}J_{n,n+1}
\left(e^{i\omega t}\sigma_n^+\sigma_{n+1}^-+
e^{-i\omega t}\sigma_{n+1}^+\sigma_n^-\right),
\end{equation}
where \(\sigma_n^\pm\) are the spin raising and lowering operators at site \(n\). An analogous one-particle description applies to coupled optical waveguides \cite{Per99,Mor99}. The total excitation-number operator \(\hat{\mathcal N}=\sum_{n=-N}^N\sigma_n^+\sigma_n^-\) commutes with \(H_{XX}(t)\), so the excitation number is conserved. In the zero- and one-excitation subspaces, a general normalized pure state can be written as
\begin{equation}
\ket{\psi(t)}=a_{\mathrm{vac}}(t)\ket{\mathrm{vac}}+\sum_{n=-N}^N a_n(t)\ket n,
\qquad |a_{\mathrm{vac}}|^2+\sum_n|a_n|^2=1,
\end{equation}
where \(\ket{\mathrm{vac}}\) is the all-down spin state and \(\ket n=\sigma_n^+\ket{\mathrm{vac}}\) denotes one excitation at site \(n\). Since the exchange Hamiltonian annihilates the vacuum, its amplitude is constant. Analogous statements hold for the star considered below. For pure states, the squared overlap fidelity with the initial state is \cite{Nie00}
\begin{equation}\label{eq:overlap}
F_{\psi}(t)=|\bra{\psi(0)}U(t)\ket{\psi(0)}|^2,
\end{equation}
where on the vacuum sector \(U(t)\) is understood as the identity. For the input \(\ket0\), this fidelity reduces to the return probability to the origin, as commonly used for CTQWs \cite{Mul11}. For an extended input such as the Gaussian packet in Fig.~\ref{fig:chain}(b), the full overlap must be used. On a sufficiently long finite chain it is close to unity at the first few multiples of \(T\), but arbitrarily long recovery times require additional care (Section~\ref{sec:time}).

To connect the return probability to quantum information recovery, encode an input qubit in the vacuum and the central-site state,
\begin{equation}
\ket{\Psi(0)}=\alpha\ket{\mathrm{vac}}+\beta\ket{0},\qquad
|\alpha|^2+|\beta|^2=1.
\end{equation}
Here \(\ket{0}\) is a one-excitation state, not the vacuum. If all other spins are initially down, the state at time \(t\) is \(\alpha\ket{\mathrm{vac}}+\beta\sum_j a_j(t)\ket{j}\), where \(a_j(t)=\bra j U(t)\ket0\). We call
\begin{equation}\label{eq:F}
 F(t)=|a_0(t)|^2,\qquad a_0(t)=\bra0 U(t)\ket0
\end{equation}
the hub return probability. The global state's overlap fidelity is \(\bigl||\alpha|^2+|\beta|^2 a_0\bigr|^2\), whereas the reduced hub density matrix is
\begin{equation}\label{eq:rho}
\rho_0(t)=
\begin{pmatrix}
1-|\beta|^2|a_0|^2&\alpha\beta^*a_0^*\\
\alpha^*\beta a_0&|\beta|^2|a_0|^2
\end{pmatrix}.
\end{equation}
Tracing out the other spins defines an amplitude-damping channel with a coherent phase. The qubit recovery fidelity,
averaged uniformly over pure input states on the Bloch sphere, is \cite{Bos03,Nie02}
\begin{equation}\label{eq:avg}
\Favg(t)=\frac12+\frac{\operatorname{Re}a_0(t)}{3}
+\frac{|a_0(t)|^2}{6}.
\end{equation}
If a calibrated local rotation about the $z$ axis is allowed to cancel \(\arg a_0\), the maximum becomes
\begin{equation}\label{eq:avgopt}
\Favg_{\rm opt}(t)=\frac12+\frac{|a_0(t)|}{3}+\frac{|a_0(t)|^2}{6}.
\end{equation}
A return probability of unity alone is insufficient for coherent qubit recovery; the phase relative to the vacuum matters. In the ideal infinite chain \(a_0(mT)=1\), hence the full qubit state is recovered without a phase correction. Equations~\eqref{eq:avg} and \eqref{eq:avgopt} are also applicable with finite boundaries or static coupling errors.

\section{Phase-engineered extended star networks}\label{sec:star}

Having established the revival mechanism in a linear chain, we now investigate how it can be extended to networks with a branching central vertex. We introduce an extended star with two groups of arms subject to opposite phase orientations and derive an exact weighted reduction to an effective bilateral chain. An appropriate matching of the central coupling norms then restores the uniform-chain Hamiltonian. We also examine the associated bright and dark sectors and their implications for the dependence of quantum state recovery on the initial excitation.

\subsection{Model and exact weighted reduction}

Star networks have been used to investigate how fields applied independently to each arm control wave-packet propagation \cite{Yus16}. Here we generalize the two sides of the one-dimensional chain to an extended star with a hub \(\ket0\) connected to \(M=M_x+M_y\) arms, each with \(N\) sites, divided into two disjoint groups \(X\) and \(Y\). Both groups \(X,Y\) contain at least one arm. The state \(\ket{s_j,n}\), \(s=x,y\), denotes an excitation in site \(n=1,\ldots,N\) of arm \(j=1,\ldots,M_s\). All internal arm bonds have hopping energy \(J_0\); the hub-to-arm bonds have arbitrary time-independent real amplitudes \(c_{s,j}\). Define radial hopping operators
\begin{equation}\label{eq:A}
 A_s=\sum_{j=1}^{M_s}\left[c_{s,j}\ket{s_j,1}\bra0+
 J_0\sum_{n=1}^{N-1}\ket{s_j,n+1}\bra{s_j,n}\right].
\end{equation}
Opposite phase orientations are prescribed by
\begin{equation}\label{eq:starH}
H_\star(t)=e^{-i\omega t}(A_x+A_y^\dagger)+
e^{i\omega t}(A_x^\dagger+A_y).
\end{equation}
A hopping towards the hub in group \(X\) carries the phase \(e^{i\omega t}\), whereas the same phase multiplies outward hopping in group \(Y\). This assignment reproduces the phase convention of the linear chain when \(M_x=M_y=1\). By construction, Eq.~\eqref{eq:starH} is Hermitian and conserves the total number of excitations in its spin-network realization. The corresponding signed coordinate operator is
\begin{equation}
D_\star=\sum_{j,n}n\ket{x_j,n}\bra{x_j,n}
-\sum_{j,n}n\ket{y_j,n}\bra{y_j,n},
\end{equation}
where each sum is taken over the respective group. As in the linear chain, apply the diagonal unitary transformation
\begin{align}
G_\star(t)={}&\ket0\bra0+
\sum_{j=1}^{M_x}\sum_{n=1}^{N}e^{-in\omega t}\ket{x_j,n}\bra{x_j,n}\nonumber\\
&+\sum_{j=1}^{M_y}\sum_{n=1}^{N}e^{in\omega t}\ket{y_j,n}\bra{y_j,n}
=e^{-i\omega tD_\star}.
\end{align}
Substitution into Eq.~\eqref{eq:gaugeH} cancels the hopping phases and gives
\begin{equation}\label{eq:starWS}
\widetilde H_\star=A_x+A_x^\dagger+A_y+A_y^\dagger-\hbar\omega D_\star.
\end{equation}
The transformation produces linear potentials of opposite sign in the two groups: \(-\hbar\omega n\) in \(X\) and \(+\hbar\omega n\) in \(Y\). These opposite gradients will allow the hub to behave as the interior of the effective chain rather than its end.

\subsection{Collective reduction and bilateral dynamics}

To analyze the hub-initiated dynamics we build on symmetry-based reductions employed in quantum state transfer and walks on graphs \cite{Chr05,Pem11,Nov15,Vie26}. Define the coupling norms
\begin{equation}\label{eq:norm}
g_s=\left(\sum_{j=1}^{M_s}c_{s,j}^2\right)^{1/2}>0
\end{equation}
and the weighted collective states
\begin{equation}\label{eq:bright}
\ket{B_{s,n}}=\frac1{g_s}\sum_{j=1}^{M_s}c_{s,j}\ket{s_j,n}.
\end{equation}
These states satisfy \(\braket{B_{s,n}|B_{r,n'}}=\delta_{sr}\delta_{nn'}\) and are orthogonal to \(\ket0\). The radial operators satisfy \(A_s\ket0=g_s\ket{B_{s,1}}\) and \(A_s\ket{B_{s,n}}=J_0\ket{B_{s,n+1}}\) for \(1\le n<N\) (zero at \(n=N\)). The adjoints give the reverse hoppings, including \(A_s^\dagger\ket{B_{s,1}}=g_s\ket0\). Each group has the same internal dynamics in every arm, so the radial hopping maps \(\ket{B_{s,n}}\) to the adjacent collective layer with amplitude \(J_0\); the first layer couples to \(\ket0\) with amplitude \(g_s\). The span of \(\ket0\) and all \(\ket{B_{s,n}}\) is thus invariant under both \(\widetilde H_\star\) and \(G_\star(t)\). We refer to it as the bright sector because it is the only sector accessible from the hub. In the permutation-symmetric special case \(c_{s,j}=J_0/\sqrt{M_s}\), it becomes the usual symmetric sector. More generally, no permutation symmetry of the hub bonds is needed.

\begin{figure}[htbp]
\centering
\resizebox{0.88\linewidth}{!}{%
\begin{tikzpicture}[
    line cap=round,
    line join=round,
    branch/.style={
        draw=black,
        line width=1.15pt
    },
    central/.style={
        double=white,
        double distance=0.7pt,
        line width=0.75pt
    },
    xcentral/.style={central,draw=Xblue},
    ycentral/.style={central,draw=Yred},
    xarrow/.style={
        -{Stealth[length=2.1mm,width=1.5mm]},
        draw=Xblue,
        line width=1.35pt
    },
    yarrow/.style={
        -{Stealth[length=2.1mm,width=1.5mm]},
        draw=Yred,
        line width=1.35pt
    },
    xsite/.style={
        circle,fill=Xblue,draw=Xblue,
        inner sep=0pt,minimum size=6.5pt
    },
    ysite/.style={
        circle,fill=Yred,draw=Yred,
        inner sep=0pt,minimum size=6.5pt
    }
]


\coordinate (O) at (0,0);

\node[font=\bfseries] at (0,3.05)
    {(a) Extended star};

\foreach \ang/\lab/\side in {
    306/1/1,
    234/2/-1
} {

    \begin{scope}[rotate=\ang]

        \draw[xcentral] (0,0) -- (0.62,0);
        \draw[branch] (0.62,0) -- (2.06,0);

        \foreach \r in {0.62,1.34,2.06} {
            \node[xsite] at (\r,0) {};
        }

        \draw[xarrow]
            (2.00,{-0.14*\side})
            --
            (1.52,{-0.14*\side});

        \draw[xarrow]
            (1.22,{-0.14*\side})
            --
            (0.76,{-0.14*\side});

        \node[Xblue] at (1.85,{0.30*\side})
            {$X_{\lab}$};

    \end{scope}
}

\foreach \ang/\lab/\side in {
    162/1/1,
    90/2/-1,
    18/3/-1
} {

    \begin{scope}[rotate=\ang]

        \draw[ycentral] (0,0) -- (0.62,0);
        \draw[branch] (0.62,0) -- (2.06,0);

        \foreach \r in {0.62,1.34,2.06} {
            \node[ysite] at (\r,0) {};
        }

        \draw[yarrow]
            (0.76,{-0.14*\side})
            --
            (1.22,{-0.14*\side});

        \draw[yarrow]
            (1.52,{-0.14*\side})
            --
            (2.00,{-0.14*\side});

        \node[Yred] at (1.85,{0.30*\side})
            {$Y_{\lab}$};

    \end{scope}
}

\fill[Rootorange] (O) circle (0.20);
\node[white,font=\bfseries] at (O) {$0$};


\draw[
    -{Stealth[length=3.2mm,width=2.4mm]},
    draw=black!80,
    line width=1.4pt
]
    (2.40,0) -- (3.95,0);

\node[
    font=\small,
    align=center,
    anchor=south
] at (3.175,0.18)
    {Bright-sector\\reduction};


\begin{scope}[shift={(4.60,0)}]

    \node[font=\bfseries] at (0,3.05)
        {(b) Effective chain};

    \draw[branch] (0,-2.46) -- (0,2.46);

    \foreach \n in {1,2,3} {

        \node[ysite] at (0,{0.82*\n}) {};

        \node[font=\small]
            at (0.38,{0.82*\n})
            {$-\n$};

    }

    \foreach \n in {1,2,3} {

        \node[xsite] at (0,{-0.82*\n}) {};

        \node[font=\small]
            at (0.38,{-0.82*\n})
            {$\n$};

    }

    \foreach \n in {0,1,2} {

        \draw[yarrow]
            (-0.20,{0.82*\n+0.17})
            --
            (-0.20,{0.82*\n+0.65});

    }

    \foreach \n in {0,1,2} {

        \draw[xarrow]
            (-0.20,{-0.82*\n-0.65})
            --
            (-0.20,{-0.82*\n-0.17});

    }

    \fill[Rootorange] (0,0) circle (0.20);
    \node[white,font=\bfseries] at (0,0) {$0$};

    \node[
        Yred,
        font=\small,
        anchor=west
    ] at (0.85,1.64)
        {Group $Y$};

    \node[
        Xblue,
        font=\small,
        anchor=west
    ] at (0.85,-1.64)
        {Group $X$};

\end{scope}


\begin{scope}[
    shift={(0,-3.05)},
    every node/.style={
        font=\small,
        anchor=west,
        inner sep=0pt
    }
]

    \draw[xcentral] (-1.65,0) -- (-1.15,0);

    \node at (-1.00,0)
        {$\displaystyle\frac{J_0}{\sqrt{M_x}}$};

    \draw[ycentral] (0.25,0) -- (0.75,0);

    \node at (0.90,0)
        {$\displaystyle\frac{J_0}{\sqrt{M_y}}$};

\end{scope}


\begin{scope}[
    shift={(4.60,-3.05)},
    every node/.style={
        font=\small,
        anchor=west,
        inner sep=0pt
    }
]

    \draw[branch] (-1.45,0) -- (-0.95,0);

    \node at (-0.80,0)
        {Uniform bonds: $J_0$};

\end{scope}

\end{tikzpicture}%
}
\caption{(a) Extended star graph with $M_x=2$ and $M_y=3$ arms. Blue and red arrows indicate the hopping directions associated with the phase factor $e^{i\omega t}$, rather than unidirectional hopping. The hub-to-arm couplings are $J_0/\sqrt{M_x}$ and $J_0/\sqrt{M_y}$, respectively, whereas all internal couplings are $J_0$. (b) Corresponding effective linear chain obtained by restricting the dynamics to the bright subspace. The collective states associated with groups $X$ and $Y$ are mapped onto the positive and negative sites of the effective chain, respectively, with uniform hopping amplitude $J_0$. Both panels are schematic}
\label{fig:star}
\end{figure}
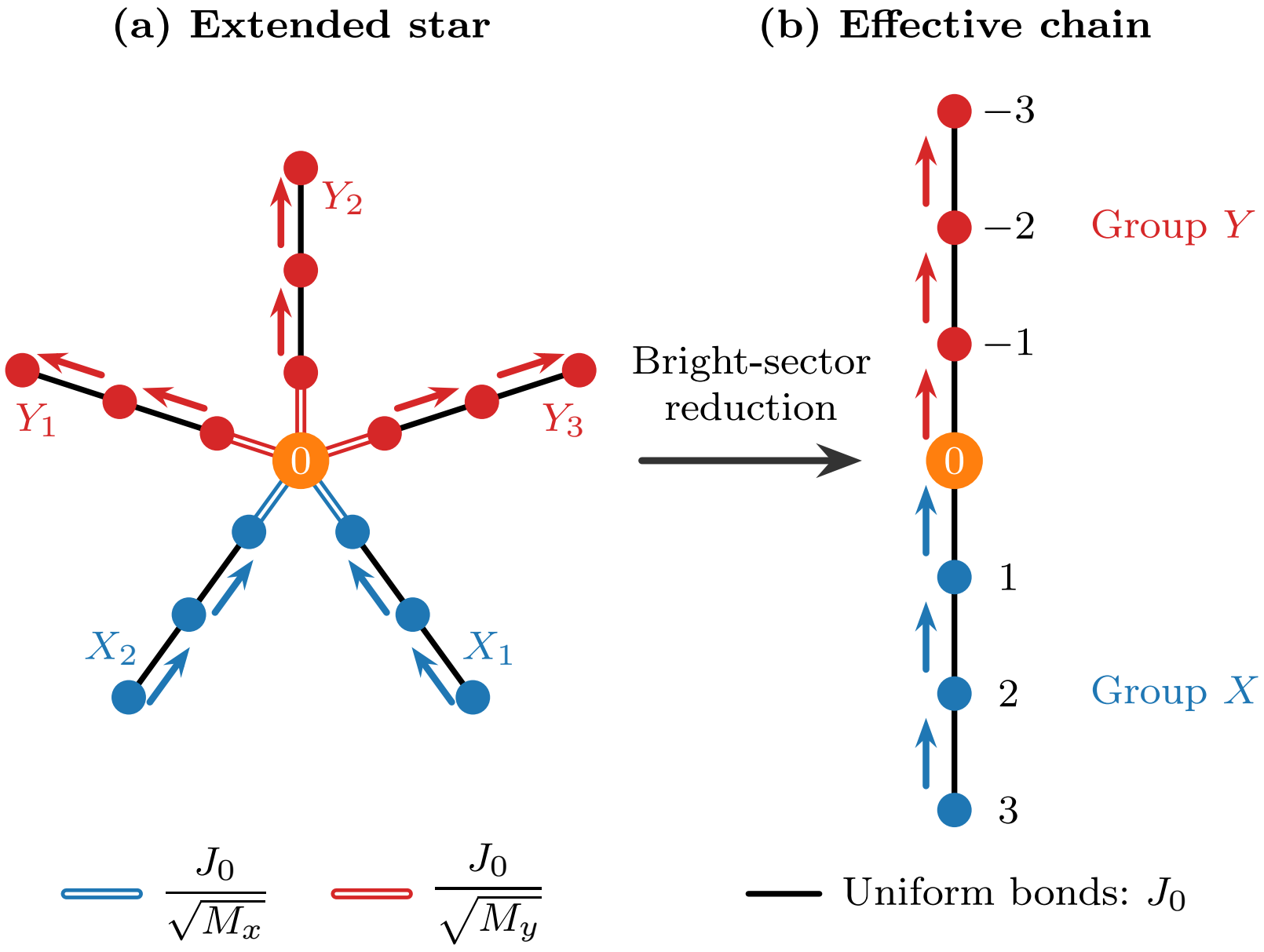

Identifying \(\ket{B_{x,n}}\equiv\ket{n}_{\rm eff}\) and \(\ket{B_{y,n}}\equiv\ket{-n}_{\rm eff}\), the exact reduced Hamiltonian is
\begin{align}\label{eq:red}
\widetilde H_{\rm eff}=\widetilde H
 &+(g_x-J_0)(\ket1_{\rm eff}\bra0_{\rm eff}+\hc)\nonumber\\
 &+(g_y-J_0)(\ket{-1}_{\rm eff}\bra0_{\rm eff}+\hc).
\end{align}
In Eq.~\eqref{eq:red}, \(\widetilde H\) is the uniform-chain Hamiltonian~\eqref{eq:ws}, expressed in the effective basis. This gives the entire hub-initiated dynamics in dimension \(2N+1\), instead of \(MN+1\). In particular,
\begin{equation}\label{eq:match}
 \sum_{j=1}^{M_x}c_{x,j}^2=\sum_{j=1}^{M_y}c_{y,j}^2=J_0^2
\end{equation}
is sufficient for \(\widetilde H_{\rm eff}=\widetilde H\). Figure~\ref{fig:star} illustrates the mapping. The individual hub couplings need not be equal. The common choice
\begin{equation}\label{eq:uniform}
c_{x,j}=J_0/\sqrt{M_x},\qquad c_{y,j}=J_0/\sqrt{M_y}
\end{equation}
enforces Eq.~\eqref{eq:match} for every positive pair \(M_x,M_y\). It recovers the symmetric collective states of the two groups,
\begin{equation}
\ket{X_n}=\frac{1}{\sqrt{M_x}}\sum_j\ket{x_j,n},
\qquad
\ket{Y_n}=\frac{1}{\sqrt{M_y}}\sum_j\ket{y_j,n}.
\end{equation} The effective hub couplings are \(\sqrt{M_x}c_{x,j}=\sqrt{M_y}c_{y,j}=J_0\) for this choice. Such square-root normalizations follow from the collective enhancement of the hub-to-layer coupling in symmetry-based network constructions \cite{Chr05,Pem11}. The signed-coordinate mapping places the \(X\) group on the positive half-axis and \(Y\) on the negative half-axis, so that the hub occupies the interior site \(n=0\).

Matching the two coupling norms permits use of Eq.~\eqref{eq:infrev} in the infinite-arm-length limit. For finite arms the hub return amplitude is \emph{exactly} independent of the number of arms and their weights under Eq.~\eqref{eq:match}, although the return need not be perfect:
\begin{equation}\label{eq:hub}
a_0(t)=\bra0_{\rm eff}e^{-i\widetilde H_{\rm eff}t/\hbar}\ket0_{\rm eff}.
\end{equation}
The corresponding hub return probability for matched infinitely long arms is explicitly
\begin{equation}\label{eq:star_bessel}
F_\infty(t)=\left[\jj_0\left(\frac{4J_0}{\hbar\omega}\sin\frac{\omega t}{2}\right)\right]^2,
\qquad F_\infty(mT)=1.
\end{equation}
At \(t=mT\), the Bessel argument vanishes and the hub state is reconstructed, regardless of the positive modulation frequency or the distribution of arms between the two groups. We stress that this statement of perfect recovery holds in the infinite-arm-length limit, whereas independence of the hub return probability from the arm multiplicities holds exactly also for finite \(N\). Equation~\eqref{eq:match} is a sufficient engineering condition, not a classification of all possible revivals at isolated parameter values.

\subsection{Dark sectors and initial-state dependence}\label{sec:dark}

The complement of the hub-accessible collective subspace also decomposes into invariant sectors. For uniform couplings within group \(s\), the combinations
\begin{equation}
\ket{B_{s,n}^{(k)}}=\frac{1}{\sqrt{M_s}}
\sum_{j=1}^{M_s}e^{2\pi i kj/M_s}\ket{s_j,n},\qquad k=1,\ldots,M_s-1,
\end{equation}
do not couple to the hub because the phase factors sum to zero. More generally, for arbitrary static real central couplings, any orthonormal basis of arm space perpendicular to the vector \(\bm c_s\) defines \(M_s-1\) independent dark sectors. Each is a semi-infinite or finite open chain of \(N\) sites, with the corresponding sign of the Wannier--Stark gradient and no connection to the hub. Consequently, the entire one-excitation Hilbert space is the orthogonal direct sum of one bright chain and \(M_x+M_y-2\) hub-decoupled chains. A local state in an individual arm has bright weight
\begin{equation}
p_{s,j}=\frac{c_{s,j}^2}{g_s^2},
\end{equation}
which is \(1/M_s\) for Eq.~\eqref{eq:uniform}. The return amplitude at time \(t\) is a coherent sum
\begin{equation}\label{eq:darkret}
a_{s_j,n}(t)=p_{s,j}\, b_{s,n}(t)+(1-p_{s,j})d_{s,n}(t),
\end{equation}
where \(b_{s,n}\) and \(d_{s,n}\) are the diagonal propagator elements in the bright chain and the corresponding dark chain, respectively, in the laboratory frame. For matched norms and infinitely long arms \(b_{s,n}(mT)=1\). The hard inner boundary of a dark sector removes the argument for universal Bloch recurrence. Hence an individual arm generally fails to revive perfectly, even though any normalized bright-sector state revives in the infinite-arm-length limit. This is not a statement excluding accidental revivals, nor does it exclude approximate recovery for states far from the dark-sector boundary.

\begin{figure}[htbp]
\centering\includegraphics[width=\linewidth]{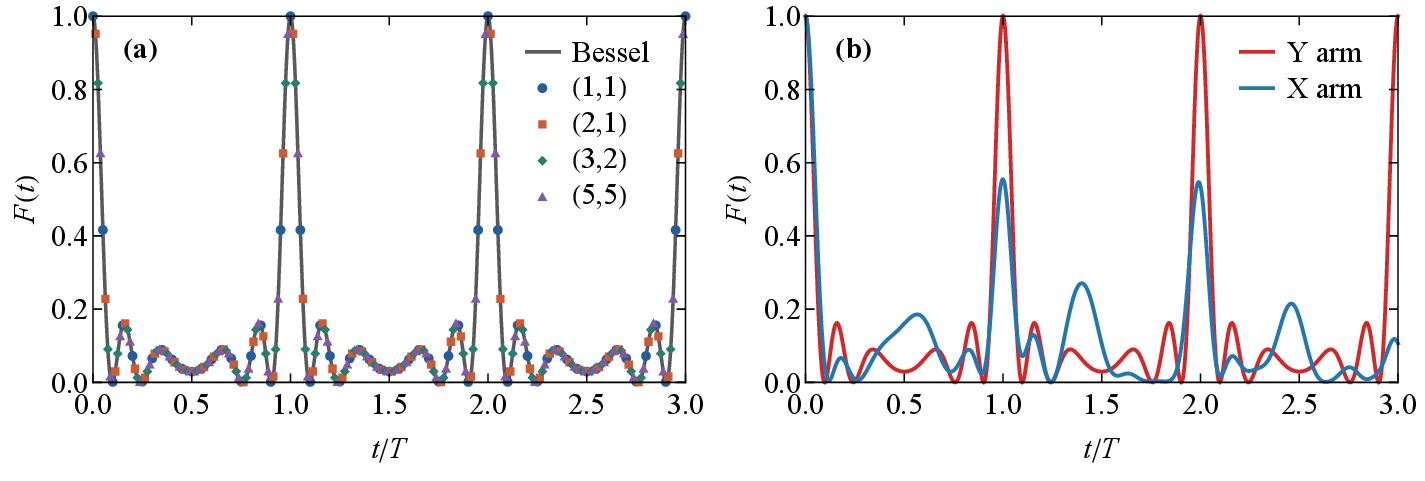}
\caption{Initial-state and multiplicity dependence for the two-group extended star with arm length \(N=40\), \(q=0.5\), and matched coupling norms. (a) Hub return probability calculated by full-star diagonalization for four partitions \((M_x,M_y)\); the symbols coincide with the infinite-chain expression, Eq.~\eqref{eq:star_bessel} (gray line), within numerical resolution. (b) Return probability to the initially occupied site, obtained by full-star diagonalization for an excitation initially localized at the first site of an individual arm of a \((2,1)\) star. The unique \(Y\) arm belongs to the bright sector and exhibits near-perfect revival, while an individual \(X\) arm has a dark-sector component and exhibits incomplete recovery}
\label{fig:sectors}
\end{figure}

Figure~\ref{fig:sectors}(a) compares the Bessel curve to independent diagonalizations of full star Hamiltonians with four different arm partitions. Panel (b) contrasts a local excitation in the unique \(Y\) arm with one in either \(X\) arm of a \((2,1)\) star. At \(q=0.5\), \(N=40\), the former belongs fully to the bright sector and returns to numerical precision; the latter yields \(F(T)\simeq0.5544\). Thus increasing the number of branches does not, by itself, enlarge the class of local inputs exhibiting perfect recovery. It is the bright-sector preparation that matters.

\section{Finite-size recovery and phase orientation}\label{sec:finite}

While perfect revivals emerge naturally in the infinite-chain limit, physical implementations necessarily involve finite networks. In this section, we investigate the influence of the arm length and modulation frequency on the one-period hub return probability, identifying an empirical frequency scale for high-fidelity recovery and examining the effects of the outer boundaries. We also compare networks with opposite and single phase orientations to clarify the role of phase engineering in the revival mechanism.

\subsection{One-period recovery and the empirical frequency scale}

\begin{figure}[htbp]
\centering\includegraphics[width=\linewidth]{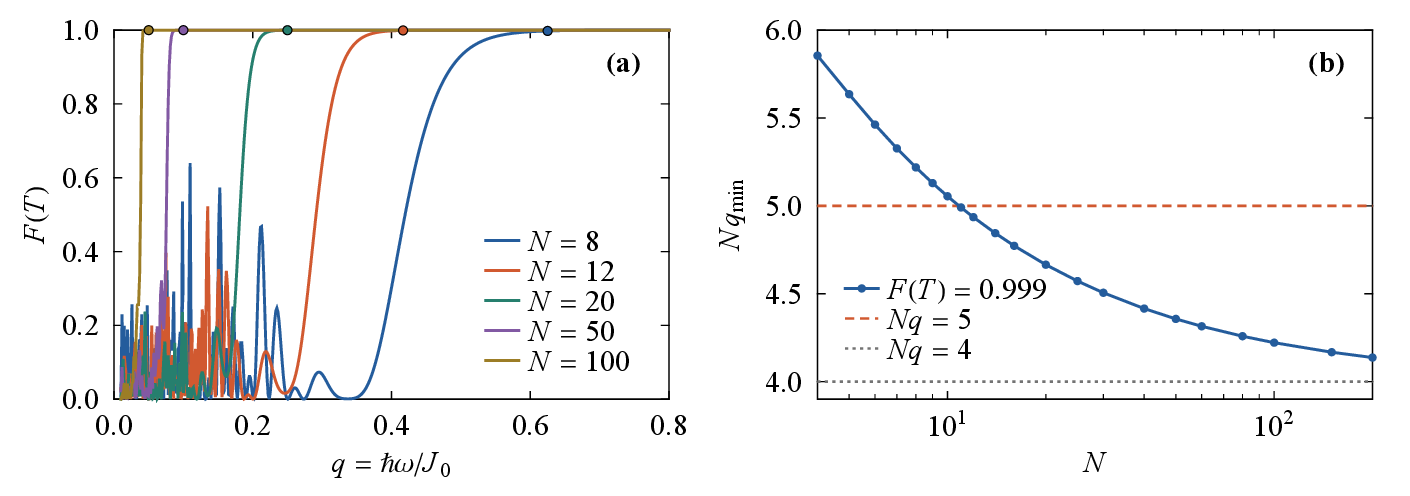}
\caption{Effect of finite arm length on hub revival for the matched bright chain, initially excited at the central site. (a) One-period hub return probability \(F(T)\), with \(T=2\pi/\omega\), versus \(q=\hbar\omega/J_0\) for \(N=8,12,20,50,100\) sites on each side of the center (\(2N+1\) sites in total). The circles mark \(q_c=5/N\), Eq.~\eqref{eq:omega_critical}. (b) Numerically estimated threshold \(Nq_{\min}\), from the last crossing of \(F(T)=0.999\) on the sampled interval \(\xi\in[2.4,12]\), as a function of \(N\). Horizontal lines mark \(\xi=5\) and the characteristic front condition \(\xi=4\)}
\label{fig:size}
\end{figure}

For finite systems, although the independence from \(M_x\) and \(M_y\) remains exact, the hub return probability at integer multiples of the period can deviate from unity owing to the outer boundaries of the arms. From Eq.~\eqref{eq:star_bessel} and the associated site amplitudes, the characteristic spatial scale is \(4J_0/(\hbar\omega)\). When the arm length is large compared with this scale, \(N\gg4/q\), the influence of the endpoints is small over a finite observation interval. The maximum front distance thus suggests \(Nq\) as the scaling variable controlling boundary errors. Figure~\ref{fig:size}(a) shows the shift of the high-return regime towards lower \(q\) with increasing \(N\). This applies equally to the linear chain and to any matched two-group star with arms of length \(N\). The numerical results suggest the following empirical
rule of thumb for high one-period hub return probability:
\begin{equation}\label{eq:omega_critical}
\omega\gtrsim\omega_c=\frac{5J_0}{N\hbar},
\qquad q_c=\frac5N.
\end{equation}
At $q=q_c$, the characteristic propagation front reaches a maximum distance of $4N/5$, corresponding to approximately $80\%$ of the arm length. This leaves a spatial margin of $N/5$ before the outer boundaries, helping to reduce boundary effects associated with the Bessel-function tails. With this frequency choice, we obtain $F(T)\simeq 0.997889$, 0.999039, 0.999907, and 0.999999945 for $N=8$, 11, 20, and 50, respectively. This empirical estimate is not universal for all states, all times, and all target return probabilities.

For a numerical estimate of a robust threshold we scan \(\xi=Nq\in[2.4,12]\), identify the last crossing of \(F(T)=1-10^{-3}\) on the scan, and refine the crossing. This procedure avoids classifying an isolated low-frequency recurrence as the start of the high-return regime. Figure~\ref{fig:size}(b) gives \(Nq_{\min}\simeq5.219,4.665,4.357,4.137\) for \(N=8,20,50,200\), respectively. The criterion \(q_c=5/N\) becomes conservative for long arms; the data trend towards the front condition \(\xi=4\), where the characteristic maximum extent of the wave packet equals the arm length, consistent with the large-order decay of the Bessel tails. Longer arms therefore permit operation at lower modulation frequencies for a fixed target hub return probability. The precise asymptotic law and a global threshold beyond the sampled interval are not asserted on the basis of this finite scan.

A useful rigorous bound follows by projecting the infinite-chain solution onto the finite chain. Let \(P_N\) be the projector onto \([-N,N]\), and \(\ket{\psi_N(t)}\) the normalized finite-chain solution from \(\ket0\). Subtracting its evolution equation from that of \(P_N\ket{\psi_\infty(t)}\), Duhamel's formula bounds the norm of their difference by the integrated missing boundary source. Equation~\eqref{eq:bessel} then gives
\begin{equation}\label{eq:boundary}
\|\ket{\psi_N(T)}-\ket0\|
 \le \frac{\sqrt2 J_0}{\hbar}\int_0^T
 |\jj_{N+1}[z(t)]|\,dt\equiv B_N(q).
\end{equation}
The factor \(\sqrt2\) accounts for the two cut bonds. Since \(1-F(T)\le \|\ket{\psi_N(T)}-\ket0\|^2\), this furnishes a sufficient single-period criterion \(B_N(q)^2\le\varepsilon\) for an infidelity tolerance \(\varepsilon\). The estimate can be conservative; it makes no compact-support approximation. For example, at \(q=5/N\) and \(N=50\), numerical quadrature gives \(B_N^2\simeq1.59\times10^{-5}\), while the actual infidelity is \(5.47\times10^{-8}\).

\subsection{Single phase orientation as a control case}

\begin{figure}[htbp]
\centering\includegraphics[width=\linewidth]{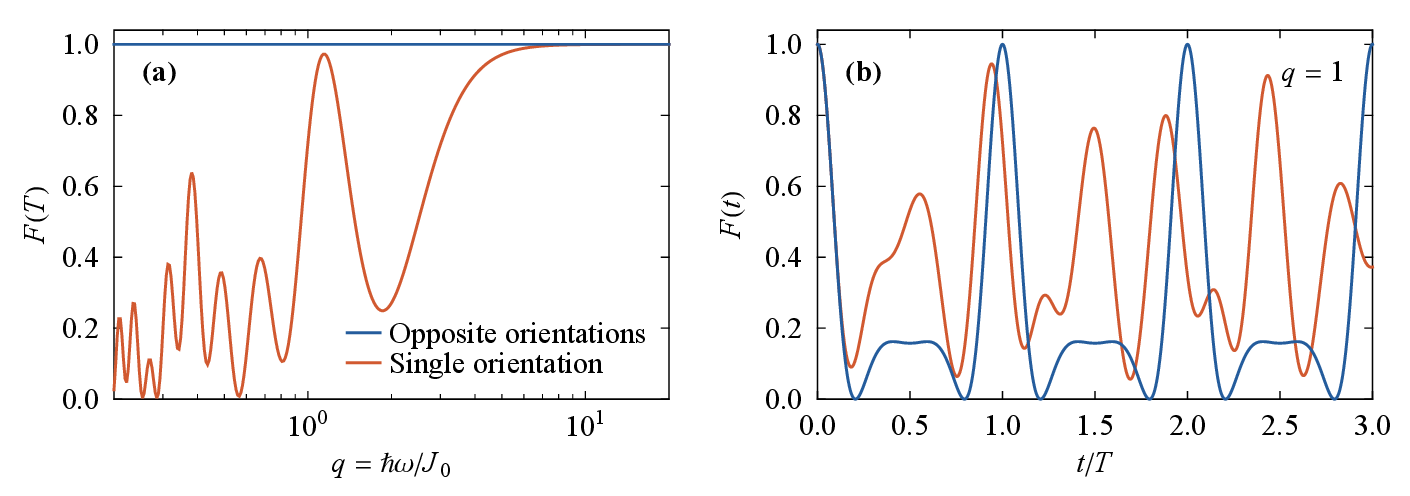}
\caption{Opposite versus single phase orientation with fixed total squared hub coupling \(2J_0^2\); the \(M=3\) single-orientation star corresponds to the half-chain in Eq.~\eqref{eq:half}, and the partition \((M_x,M_y)=(2,1)\) is an example of the matched bilateral star. The initial excitation is at the central vertex. (a) One-period hub return probability, with the exact infinite bilateral value shown for comparison; the half-chain uses \(N=\max(60,\lceil16/q\rceil)\). (b) Time-dependent hub return probability at \(q=1\), \(N=60\), for both models}
\label{fig:orientation}
\end{figure}

To isolate the role of the division into two groups, consider the direct generalization to \(M\) arms in which every phase \(e^{i\omega t}\) is associated with hopping towards the central vertex. Take uniform central couplings \(J_0\sqrt{2/M}\), preserving the linear-chain bond value for \(M=2\) and the total squared hub coupling \(2J_0^2\) of the matched two-group model. With \(\ket{j,n}\) denoting site \(n\) of arm \(j\), the laboratory Hamiltonian is
\begin{align}
H_{\rm single}(t)={}&J_0\sum_{j=1}^M\Bigg[
\sqrt{2/M}\left(e^{i\omega t}\ket0\bra{j,1}+\hc\right)\nonumber\\
&\qquad+\sum_{n=1}^{N-1}\left(e^{i\omega t}\ket{j,n}\bra{j,n+1}+\hc\right)\Bigg].
\end{align}
Even for \(M=2\), this is not the phase-modulated bilateral chain of Eq.~\eqref{eq:lab}: on the negative half of that chain the phase \(e^{i\omega t}\) multiplies outward rather than inward hopping. Applying the radial gauge with phase \(e^{-in\omega t}\) in all arms creates a potential \(-\hbar\omega n\) in every arm. In the symmetric radial basis \(\ket{n_{\rm sym}}=M^{-1/2}\sum_j\ket{j,n}\), the effective central bond equals \(\sqrt{M}J_0\sqrt{2/M}=\sqrt2J_0\). Dropping the symmetric-sector subscript, the resulting Hamiltonian is the half-chain
\begin{align}\label{eq:half}
\widetilde H_{\mathrm{half}}={}&\sqrt2 J_0(\ket1\bra0+\hc)
+J_0\sum_{n=1}^{N-1}(\ket{n+1}\bra n+\hc)
-\hbar\omega\sum_{n=1}^{N}n\ket n\bra n.
\end{align}
Here the hub is a boundary rather than an interior point. Even for \(N\to\infty\), the half-chain does not inherit the uniform bilateral translation algebra. Its spectrum is generally not an equally spaced ladder; perfect periodic recurrence is therefore not guaranteed. Figure~\ref{fig:orientation} compares the models as a function of frequency and time. For the half-chain, \(F(T)\) is approximately \(0.7234\) at \(q=1\), \(0.9729\) at \(q=1.14\), and \(0.9138\) at \(q=4\), illustrating its nonmonotonic behavior. At \(q=1\), the one-, two-, and three-period returns are approximately \(0.7234\), \(0.3472\), and \(0.3723\), respectively; the corresponding opposite-orientation chain with \(N=60\) recovers to numerical precision at these times. At large \(q\) the return approaches unity because the evolution during one period becomes weak. This comparison highlights the role of opposite signs of the potential gradient in removing the junction boundary from the addressed sector, rather than the mere use of time-dependent phases.

\section{Robustness and collective compensation}\label{sec:disorder}

The recovery mechanism relies on matching the norms of the coupling vectors connecting the hub to the two groups of arms. We therefore investigate its robustness against static imperfections in these couplings, distinguishing the effects of statistical fluctuations from those of systematic deviations. We examine how increasing the number of arms affects the hub return probability and develop two complementary strategies based on exact collective compensation and statistical normalization. Their effectiveness and limitations are assessed through analytical arguments and numerical simulations. Related calibration strategies have been investigated in dimerized spin chains, where adjustments to the external couplings compensate for disorder-induced detuning of an effective transfer resonance \cite{Cor26SSH}.

\subsection{Static coupling errors: exact reduction}

Exact revival in the infinite matched bright chain relies on the central norm-matching condition, Eq.~\eqref{eq:match}. In a real implementation the central couplings cannot be adjusted with arbitrary accuracy; the sensitivity to coupling imperfections is also a central issue in perfect-state-transfer protocols \cite{DeC05,Zwi11}. Since these couplings are the key ingredient of the construction, we restrict the following analysis to deviations between the hub and the first site of each arm, maintaining the common hopping amplitude \(J_0\) in all internal bonds. Suppose the central bonds are imperfect,
\begin{equation}\label{eq:err}
c_{s,j}=\frac{J_0}{\sqrt{M_s}}(1+\eta_{s,j}),
\end{equation}
where real \(\eta_{s,j}\) are static relative errors. The internal arms and phase gradients remain identical within each group. Equations~\eqref{eq:norm}--\eqref{eq:red} are still exact; the effective coupling is
\begin{equation}\label{eq:gdis}
\frac{g_s}{J_0}=\sqrt{\frac1{M_s}\sum_{j=1}^{M_s}(1+\eta_{s,j})^2}.
\end{equation}
In the rotating frame the two hub-adjacent links thus act as local hopping defects. Local lattice defects generally perturb Bloch oscillations and recurrence \cite{Lon10}; here their two strengths arise directly from the geometry and the coupling vector norms. Indeed, in group \(X\) the normalized weighted layer state is proportional to \(\sum_j(1+\eta_{x,j})\ket{x_j,n}\), and analogously for group \(Y\); internal radial hoppings preserve these relative weights. The disorder does not mix the weighted bright sector with the corresponding dark sectors, even though it breaks permutation symmetry. The reduction thus remains exact for static nonuniform central couplings, as verified by comparing full-star and effective-chain diagonalizations (Appendix~\ref{app:num}).

Two consequences follow. First, only the norms affect hub retrieval: changing them generally perturbs the ladder and introduces an error even in the absence of the outer boundaries. Second, the ideal reduced chain is recovered whenever \(\sum_{j=1}^{M_s}(1+\eta_{s,j})^2=M_s\) for each group, regardless of the individual deviations. This suggests a compensated Hamiltonian in which each central coupling vector is normalized collectively:
\begin{equation}\label{eq:comp}
 c_{s,j}^{\rm comp}=\frac{J_0(1+\eta_{s,j})}{\sqrt{\sum_{\ell=1}^{M_s}(1+\eta_{s,\ell})^2}}.
\end{equation}
Whenever the norms are nonzero, Eq.~\eqref{eq:comp} yields \(g_x=g_y=J_0\) exactly for every realization, irrespective of error magnitude. The hub return amplitude, the hub return probability, and the qubit recovery fidelities then coincide with
those of the matched, \emph{finite} ideal network, including its residual boundary errors. For infinitely long arms, this yields perfect coherent revivals. The scheme requires measuring or calibrating the norm of each group and being able to rescale all its hub couplings by a common factor; it does not require correcting the individual errors. The radial collective states themselves retain the original relative weights. Consequently, matching the norms restores the entire bright-chain evolution but not necessarily the physical distribution among individual arms.

\subsection{Fluctuations and systematic bias}

Now let the errors within and between the groups be independent and identically distributed, with mean \(\mu\), variance \(\sigma^2\), and finite fourth moment. Write \(X_{s,j}=(1+\eta_{s,j})^2\) and \(\lambda=\mathbb E X=(1+\mu)^2+\sigma^2>0\). Equation~\eqref{eq:gdis} is a root-mean-square average; by the strong law of large numbers,
\begin{equation}\label{eq:lln}
g_s/J_0\xrightarrow[M_s\to\infty]{\mathrm{a.s.}}\sqrt{\lambda}.
\end{equation}
In particular, zero-mean relative errors do not imply an unbiased effective hopping. For small errors the second-order expansion gives
\begin{equation}\label{eq:expansion}
\frac{g_s}{J_0}=1+\bar\eta_s+
\frac12(\overline{\eta_s^2}-\bar\eta_s^2)+O(\eta_{\max}^3),
\end{equation}
where the bars are sample means and \(\eta_{\max}\) bounds the absolute error. For \(\mu=0\), the ensemble mean is \(1+\frac12\sigma^2(1-M_s^{-1})+O(\eta_{\max}^3)\). In addition, the delta method gives
\begin{equation}\label{eq:clt}
\operatorname{Var}(g_s/J_0)=\frac{\operatorname{Var}(X)}{4\lambda M_s}+o(M_s^{-1}).
\end{equation}
The statistical fluctuations vanish, but the bias does not in general.

To connect the coupling errors to infidelity, let \(\epsilon_s=g_s/J_0-1\) and \(V_x=\ket1\bra0+\hc\), \(V_y=\ket{-1}\bra0+\hc\) in the effective basis. In the infinite matched chain, the interaction-picture perturbation over one period gives
\begin{align}
K_s&=\frac{J_0}{\hbar}\int_0^T U_0^\dagger(t)V_s U_0(t)\,dt,\\
1-F(T)&=\sum_{s,r=x,y}C_{sr}\epsilon_s\epsilon_r+O(\|\bm\epsilon\|^3),\label{eq:quad}\\
C_{sr}&=\operatorname{Re}\bra0 K_s Q K_r\ket0,\qquad Q=\Id-\ket0\bra0.
\end{align}
Here \(U_0(t)=\exp[-i\widetilde H t/\hbar]\) is the ideal \emph{rotating-frame} propagator. The matrix \(C\) is real symmetric and positive semidefinite; the leading term is the probability leaked from the hub at \(T\), computed from the first-order correction to the state. For symmetric weak errors \(\eta_{s,j}\sim\mathcal U[-\eta,\eta]\), \(\sigma^2=\eta^2/3\). Set \(M_x=M_y=K\), so that \(M=2K\). To leading order at fixed \(K\), independence and zero mean give
\begin{equation}\label{eq:leading}
1-\mathbb E F(T)=\frac{\eta^2}{3K}(C_{xx}+C_{yy})+o(\eta^2).
\end{equation}
However, taking \(K\) large at fixed \(\eta\) leaves a deterministic mismatch
\begin{equation}
\epsilon_\infty=\sqrt{1+\eta^2/3}-1=\eta^2/6+O(\eta^4).
\end{equation}
The large-multiplicity asymptote in the infinite-arm-length limit at weak disorder is therefore
\begin{equation}\label{eq:floor}
1-F_{\rm lim}(T)=\frac{\eta^4}{36}
 (C_{xx}+2C_{xy}+C_{yy})+O(\eta^6).
\end{equation}
The cross term in Eq.~\eqref{eq:quad} does not in general vanish beyond leading order: independent biased effective couplings have a nonzero product of means. Hence a \(1/K\) law describes the fluctuation-dominated regime, not an unlimited recovery as \(K\to\infty\). As shown below, the quartic coefficient in Eq.~\eqref{eq:floor} is strictly positive for every finite $q>0$ in the infinite-arm-length limit. For finite \(N\), the expansion is around a slightly imperfect reference; boundary errors and mixed terms must be retained if they are comparable to the coupling errors. The exact finite-\(N\) limit follows directly by inserting \(g_s=J_0\sqrt{\lambda}\) in Eq.~\eqref{eq:red}.

The perturbative coefficients can be evaluated directly in the Wannier--Stark eigenbasis. For the infinite uniform chain, the eigenstates and eigenenergies are
\begin{equation}
\ket{W_m}=
\sum_{n\in\mathbb Z}
\jj_{n-m}(2/q)\ket{n},
\qquad
E_m=-m\hbar\omega.
\end{equation}
Since the integration defining $K_s$ extends over one complete modulation period, its off-diagonal matrix elements in this basis vanish. Consequently,
\begin{equation}
K_s=\sum_{m\in\mathbb Z}
\kappa_{s,m}\ket{W_m}\bra{W_m},
\end{equation}
where
\begin{equation}
\kappa_{s,m}=
\frac{4\pi}{q}
\jj_{-m}(2/q)\jj_{\tau_s-m}(2/q),
\end{equation}
with $\tau_x=+1$ and $\tau_y=-1$.

Introducing the spectral weights $p_m=\jj_{-m}^2(2/q)$, the coefficients of Eq.~\eqref{eq:quad} become
\begin{equation}\label{eq:bessel_covariance}
C_{sr}=\sum_m p_m\kappa_{s,m}\kappa_{r,m}-
\left(\sum_m p_m\kappa_{s,m}\right)
\left(\sum_m p_m\kappa_{r,m}\right).
\end{equation}
Thus, the matrix $C$ is a weighted covariance matrix in the Wannier--Stark eigenbasis. The combination entering Eq.~\eqref{eq:floor} can be simplified further. Using $\jj_{-m}(x)=(-1)^m\jj_m(x)$ and the recurrence relation $\jj_{m-1}(x)+\jj_{m+1}(x)=(2m/x)\jj_m(x)$, with $x=2/q$, we obtain
\begin{equation}\label{eq:kappa_sum}
\kappa_{x,m}+\kappa_{y,m}=-4\pi m\jj_m^2(2/q).
\end{equation}
This combination is odd in $m$, whereas the weights $p_m$ are even, so its weighted mean vanishes. Moreover, $\kappa_{x,-m}=-\kappa_{y,m}$ implies $C_{xx}=C_{yy}$. Therefore,
\begin{equation}\label{eq:covariance_sum}
C_{xx}+2C_{xy}+C_{yy}=16\pi^2\sum_{m\in\mathbb Z}m^2\jj_m^6(2/q),
\end{equation}
and Eq.~\eqref{eq:floor} takes the explicit single-sum form
\begin{equation}\label{eq:floor_bessel}
1-F_{\rm lim}(T)=\frac{4\pi^2\eta^4}{9}\sum_{m\in\mathbb Z}m^2\jj_m^6(2/q)+O(\eta^6).
\end{equation}

The $m=0$ term vanishes, while contributions from large $|m|$ decay rapidly at fixed $q$. Since $\sum_{m\in\mathbb Z}m^2\jj_m^2(2/q)=2/q^2>0$, the sum in Eq.~\eqref{eq:floor_bessel} is strictly positive for every finite $q>0$. Thus, at fixed $q$, the systematic mismatch in the large-multiplicity and infinite-arm-length limits produces a residual infidelity of order $\eta^4$ for weak symmetric disorder.

Equations~\eqref{eq:bessel_covariance} and \eqref{eq:floor_bessel} provide a means of evaluating the sensitivity to hub-coupling errors independently of disorder sampling and without fitting the numerical return probabilities.

\subsection{Numerical disorder study and statistical normalization}

\begin{figure}[htbp]
\centering\includegraphics[width=\linewidth]{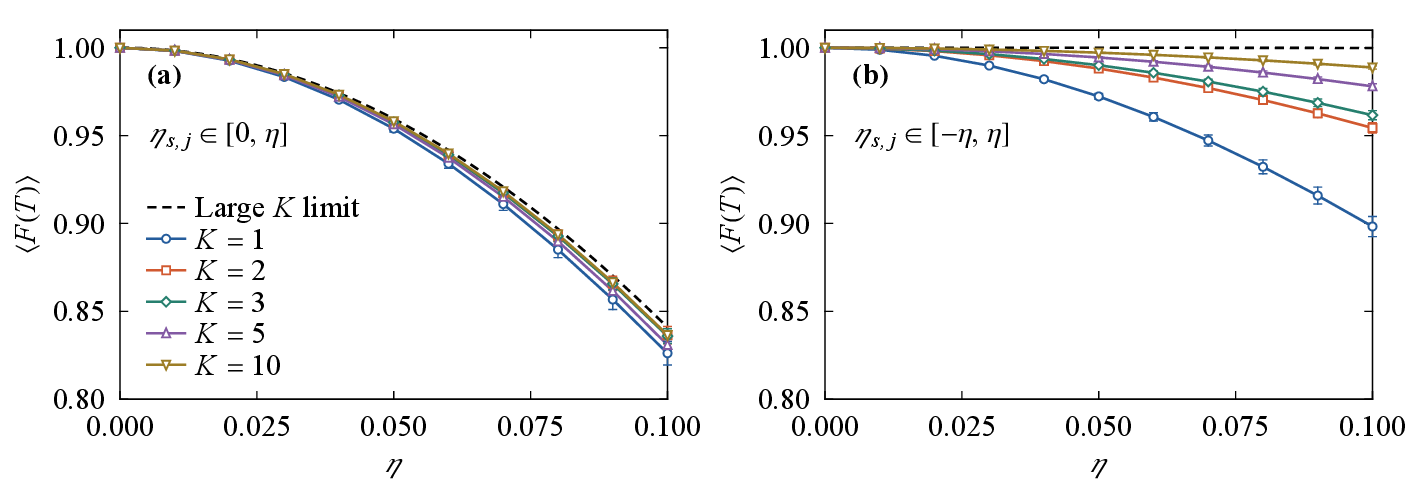}
\caption{Ensemble-averaged hub return probability at \(N=50\), \(q=0.1\), versus maximum relative error \(\eta\) for \(M_x=M_y=K\). (a) Independent uniform errors on \([0,\eta]\); (b) independent uniform errors on \([-\eta,\eta]\). Each symbol averages 300 realizations; vertical bars show standard errors of the mean. Dashed lines are the deterministic large-\(K\) limits obtained from Eq.~\eqref{eq:lln}}
\label{fig:disorder}
\end{figure}

We compare positive relative errors \(\mathcal U[0,\eta]\) with symmetric errors \(\mathcal U[-\eta,\eta]\). Their squared-norm asymptotes are \(\lambda_+=1+\eta+\eta^2/3\) and \(\lambda_0=1+\eta^2/3\), respectively. For positive errors there is a first-order systematic shift, so increasing the number of arms reduces fluctuations but leaves a substantial displacement of the effective couplings. For symmetric errors the first-order bias vanishes, and redundancy suppresses the leading fluctuations. Figure~\ref{fig:disorder} compares ensemble-averaged one-period return for \(K=1,2,3,5,10\) at \(N=50\), \(q=0.1\). For each value of \(K\) and each disorder distribution, the same 300 random realizations are rescaled across different values of \(\eta\), as detailed in Appendix~\ref{app:num}. At \(\eta=0.1\), the results reproduce the qualitatively different trends of the two disorder scenarios: \(F(T)\) is approximately \(0.826\) for \(K=1\) and \(0.836\) for \(K=10\) with positive errors. The deterministic large-\(K\) curve corresponds to both central effective bonds set to \(J_0\sqrt{1+\eta+\eta^2/3}\), showing that the loss is predominantly associated with the systematic shift of the effective couplings. For symmetric errors, the return rises from approximately \(0.898\) to \(0.954\), \(0.962\), \(0.978\), and \(0.989\) as \(K\) increases from 1 to 2, 3, 5, and 10, respectively. In this range the infidelity decreases approximately as \(1/K\), consistent with Eq.~\eqref{eq:leading}, not with indefinite suppression at fixed disorder strength. These are averages over static realizations, not averages over time.

If the error distribution is known but individual realizations are not calibrated, one can pre-normalize the central bond amplitudes statistically:
\begin{equation}\label{eq:stat}
c_{s,j}^{\rm stat}=\frac{J_0(1+\eta_{s,j})}{\sqrt{M_s\lambda}}.
\end{equation}
This is distinct from Eq.~\eqref{eq:comp}. For finite \(M_s\), the realized coupling norm fluctuates, but it converges to \(J_0\) almost surely as \(M_s\to\infty\). The mean squared effective coupling is already \(J_0^2\) for any \(M_s\). The delta method now gives \(\operatorname{Var}(g_s^{\rm stat}/J_0)\sim\operatorname{Var}(X)/(4\lambda^2 M_s)\). Under the assumptions of Eq.~\eqref{eq:quad} the corresponding infidelity is fluctuation dominated, decreasing as \(1/K\) at fixed error strength for large \(K\). For finite branches its asymptote is the ideal finite-\(N\) return, rather than necessarily unity. Statistical normalization presupposes a known multiplicative error distribution unaffected by the chosen normalization.

\begin{figure}[htbp]
\centering\includegraphics[width=.9\linewidth]{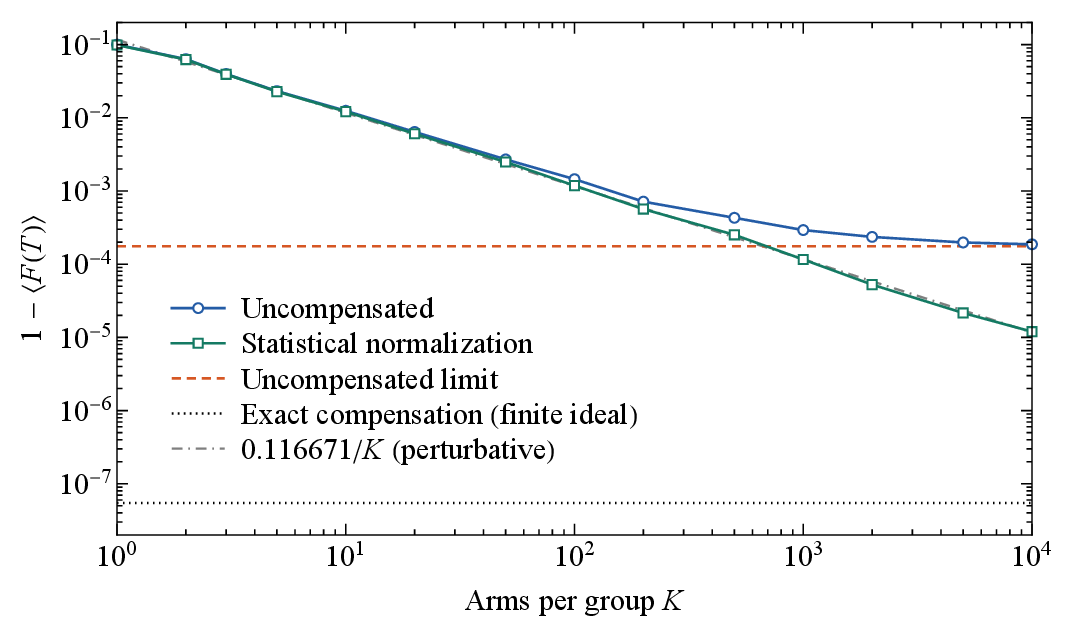}
\caption{Infidelity under symmetric relative errors at $N=50$, $q=0.1$, and $\eta=0.1$. Symbols with standard-error bars correspond to 400 independent realizations per $K$; the same realizations are used for uncompensated and statistically normalized bonds. Horizontal lines show the deterministic uncompensated limit and the finite ideal return restored by exact collective normalization. The gray dash-dotted line represents the perturbative prediction $0.116671/K$, obtained from
Eqs.~\eqref{eq:bessel_covariance} and \eqref{eq:leading}, without fitting the numerical data}
\label{fig:comp}
\end{figure}

Figure~\ref{fig:comp} extends the symmetric-error study up to \(K=10^4\), comparing all three strategies. For \(N=50\), \(q=0.1\), \(\eta=0.1\), the uncompensated asymptotic hub return probability is \(0.999824385\), whereas the exactly compensated hub return probability is \(0.999999945\) at every \(K\). Statistical normalization continues to improve as \(K\) increases, approaching the finite ideal value. From Eq.~\eqref{eq:avg}, the corresponding average qubit recovery fidelities without phase correction are approximately \(0.99994146\) and \(0.999999982\), respectively (the return amplitudes are real and positive in these two symmetric cases). For an asymmetric example \(g_x/J_0=1.1,\ g_y/J_0=0.9\) at the same \(N,q\), we obtain \(a_0(T)\simeq0.965272-0.022612i\), \(F(T)\simeq0.932261\), and \(\Favg(T)\simeq0.977134\); phase correction raises the latter to \(0.977223\). The threshold of the plateau is not universal; it depends on \(\omega,N,\eta\) and the sensitivity to defects. This distinction between self-averaging and calibration is central to the robustness of the proposed network.

For the parameters considered in Fig.~\ref{fig:comp}, evaluation of Eq.~\eqref{eq:bessel_covariance} gives $C_{xx}=C_{yy}\simeq17.500661$ and $C_{xy}=C_{yx}\simeq14.075186$. For $\eta=0.1$, Eq.~\eqref{eq:leading} therefore predicts
\begin{equation}\label{eq:pert_scaling}
1-\mathbb{E}F(T)\simeq\frac{0.116671}{K}
\end{equation}
in the fluctuation-dominated regime. Furthermore, Eq.~\eqref{eq:floor} predicts an asymptotic infidelity of approximately $1.754214\times10^{-4}$, in close agreement with the value $1.756154\times10^{-4}$ obtained directly for the finite chain with $N=50$. Equating the leading fluctuation contribution with the asymptotic bias contribution yields an estimated
crossover multiplicity $K_{\times}\simeq665$. Although this estimate does not define a sharp threshold, it characterizes the transition from the inverse-multiplicity regime to the bias-dominated regime observed in Fig.~\ref{fig:comp}. These predictions follow directly from perturbation theory rather than from a fit to the disorder-averaged numerical data.

The role of the outer boundaries can also be assessed at fixed modulation frequency in the presence of a central defect. For \(M_x=M_y=3\), \(q=0.6\), and positive errors on \([0,\eta]\), a check using 200 common realizations for \(N=10,15,\ldots,50\) gives mean return values near 0.9994, 0.9964, 0.9859, and 0.9449 for error strengths 0.01, 0.025, 0.05, and 0.1, respectively. The differences between the simulated arm lengths are small (below \(6\times10^{-5}\) for these error strengths), consistent with a central defect and a wave packet that barely samples the outer boundaries. This indicates that the ensemble-averaged hub infidelity is almost independent of arm length in this regime, although this independence is not exact.

The exact reduction requires identical internal arm Hamiltonians within each group and static coupling vectors. Independently disordered internal bonds or site energies, such as local impurities, can make different arms of the same group inequivalent and invalidate the weighted reduction. Static spatial disorder in lattices and walks may also induce Anderson localization \cite{And58,Sch11}, a different mechanism from the phase-induced bounded spreading studied here. Unequal arm lengths within a group, time-dependent fluctuations of relative hub weights, or environmental decoherence may similarly invalidate the reduction or the recovery. In these cases the complete star Hamiltonian or an extended dynamical model is generally required; their study is left for future work. In particular, the above statistical suppression is not an error-correction code and does not provide decoherence protection.

\section{Temporal stability of stroboscopic recovery}\label{sec:time}

In a finite chain, eigenphase deviations from an equally spaced Wannier--Stark spectrum cannot be neglected indefinitely. For eigenstates \(\ket{E_\nu}\) of \(\widetilde H_{\rm eff}\) with eigenvalues \(E_\nu\), define the hub weights \(w_\nu=|\braket{E_\nu|0_{\rm eff}}|^2\) and the phases \(\phi_\nu=T E_\nu/\hbar\) modulo \(2\pi\). At integer \(m\),
\begin{equation}\label{eq:spec}
a_0(mT)=\sum_\nu w_\nu e^{-im\phi_\nu}.
\end{equation}
Thus the exact identity
\begin{equation}\label{eq:dphase}
1-F(mT)=2\sum_{\nu,\mu}w_\nu w_\mu
\sin^2\left[\frac{m(\phi_\nu-\phi_\mu)}{2}\right]
\end{equation}
implies the bound
\begin{equation}\label{eq:boundm}
1-F(mT)\le m^2[1-F(T)].
\end{equation}
Here we used \(|\sin(mx)|\le m|\sin x|\) for integer \(m\). The bound applies to any stroboscopic unitary, not only the uniform chain. When the significantly weighted phase differences are small on the time scale of interest, Eq.~\eqref{eq:dphase} reduces to \(1-F(mT)\simeq m^2\operatorname{Var}_w(\phi)\) on a consistent unwrapped phase branch. The bound is preferable when phases are not all perturbatively small. In combination with Eq.~\eqref{eq:boundary}, it provides a sufficient design condition for a prescribed horizon \(L\): \(L^2 B_N(q)^2\le\varepsilon\).

For a prescribed infidelity tolerance $\varepsilon$ and $F(T)<1$, Eq.~\eqref{eq:boundm} provides a sufficient condition for maintaining $F(mT)\geq 1-\varepsilon$, namely
\begin{equation}\label{eq:guaranteed_periods}
m\leq\sqrt{\frac{\varepsilon}{1-F(T)}}.
\end{equation}
This expression provides a conservative estimate of the number of consecutive periods over which the desired hub return probability is guaranteed. Taking $\varepsilon=10^{-3}$, $N=50$, and $q=5/N$, a one-period infidelity of approximately $5.468\times10^{-8}$ guarantees $F(mT)\geq0.999$ for $m=1,\ldots,135$, while direct numerical evaluation shows that the hub
return probability remains above this threshold throughout the first $10^3$ periods.

\begin{figure}[htbp]
\centering\includegraphics[width=\linewidth]{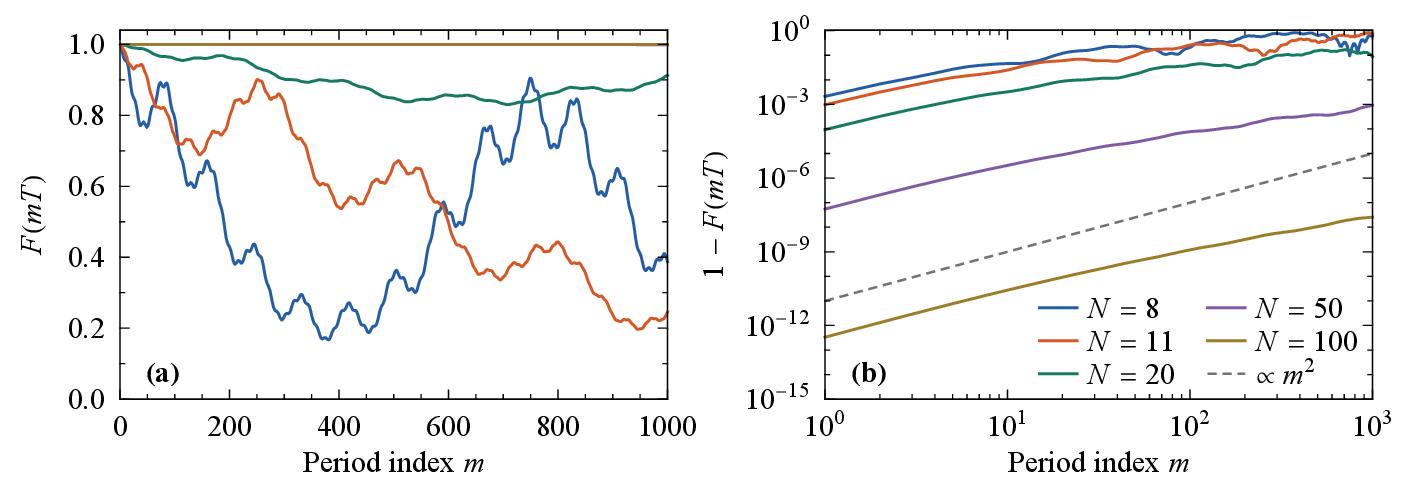}
\caption{Stroboscopic recovery in matched finite networks with $N=8,11,20,50,100$ and $q=5/N$, for $m=1,\ldots,1000$. (a) Hub return probability $F(mT)$. (b) Corresponding infidelity on logarithmic axes. The gray dashed line indicates the quadratic scaling $\propto m^2$ as a guide to the eye, rather than a fit or a rigorous upper bound. The numerical floor in panel (b) is $10^{-15}$ for plotting purposes only}
\label{fig:long}
\end{figure}

To illustrate the actual long-time dynamics, at \(q=5/N\), a system with \(N=11\) has \(F(T)\simeq0.999039\), but \(F(100T)\simeq0.740092\) and \(F(1000T)\simeq0.245093\). At \(N=50\) these values become \(0.999999945,0.999923,0.999081\). Figure~\ref{fig:long} shows the complete sequence up to \(10^3\) periods. These coherent errors reflect spectral dephasing due to finite boundaries, not irreversibility or environmental decoherence. A high return after a single period does not guarantee high return indefinitely; longer arms or stronger gradients may be required for a specified storage-and-retrieval schedule. For uncorrected qubit recovery one additionally requires the phase of Eq.~\eqref{eq:spec}; a simple sufficient bound is \(|a_0(mT)-1|\le m\|(U(T)-\Id)\ket0\|\) by telescoping the unitary powers.

\section{Coherent distribution and retrieval of information}\label{sec:protocol}

The weighted reduction also describes the distribution of a single excitation in the physical network: for matched \(g_x=g_y=J_0\) and infinitely long arms,
\begin{align}
P_{x_j,n}(t)&=\frac{c_{x,j}^2}{J_0^2}\jj_n^2[z(t)],\\
P_{y_j,n}(t)&=\frac{c_{y,j}^2}{J_0^2}\jj_{-n}^2[z(t)].
\end{align}
By the Bessel normalization identity and \(\jj_{-n}^2=\jj_n^2\), the integrated arm occupations are
\begin{equation}\label{eq:arms}
P_{s_j}(t)=\frac{c_{s,j}^2}{2J_0^2}[1-F_\infty(t)].
\end{equation}
Each phase group receives half the probability outside the hub. Within a group, the individual coupling weights control its distribution among arms. At fixed norm the weights can be changed without altering the hub recovery. This is a property of the actual branching geometry rather than only the effective one-dimensional motion.

\begin{figure}[htbp]
\centering\includegraphics[width=\linewidth]{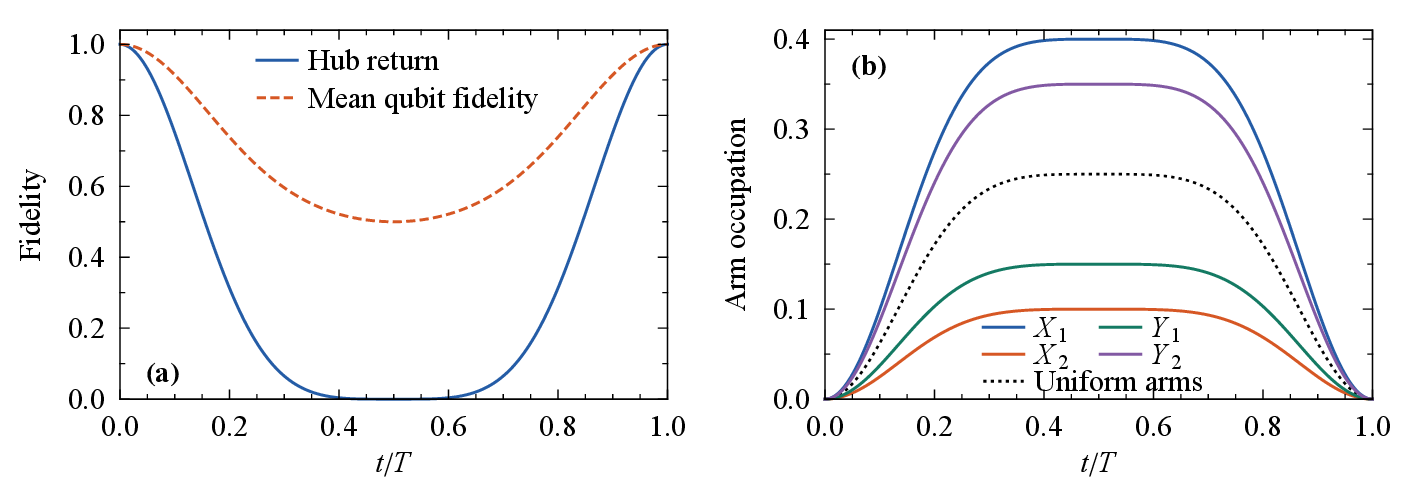}
\caption{Coherent sharing and recovery of quantum information on a matched star with two infinitely long arms in each group at $q=4/z_1$. (a) Hub return probability and Bloch-sphere-averaged qubit recovery fidelity without phase correction. (b) Integrated occupation probabilities of the individual arms for an excitation initially localized at the hub, with squared relative coupling weights $(0.8,0.2)$ in $X$ and $(0.3,0.7)$ in $Y$. The dotted line indicates the occupation probability of each arm for uniform coupling weights. For an arbitrary input qubit $\alpha\ket{\mathrm{vac}}+\beta\ket{0}$, the occupation probabilities in panel (b) are multiplied by $|\beta|^2$}
\label{fig:protocol}
\end{figure}

A useful operating point is \(q=4/z_1\simeq1.6633\), where \(z_1=2.404825558\) is the first positive zero of \(\jj_0\). At \(t=T/2\), the hub is empty, \(F_\infty(T/2)=0\), and the excitation is coherently distributed over the arms; at \(T\) it is recovered. Figure~\ref{fig:protocol}(a) shows the time dependence of the hub return probability and the average qubit recovery fidelity without phase correction. In particular \(\Favg(T/2)=1/2\), because the initial qubit is then encoded outside the hub, while \(\Favg(T)=1\). Panel (b) compares uniform arm weights with an example \(c_{x,1}^2/J_0^2=0.8\), \(c_{x,2}^2/J_0^2=0.2\), \(c_{y,1}^2/J_0^2=0.3\), \(c_{y,2}^2/J_0^2=0.7\). Both choices share identical hub dynamics.

The distribution can be expressed as a multipartite single-excitation encoding. At \(t=T/2\), define a normalized logical excitation of each arm from its radial amplitudes, using the corresponding signed-index solution of Eq.~\eqref{eq:bessel}. Explicitly, for \(s=x,y\), set \(\tau_x=+1,\tau_y=-1\) and
\begin{equation}
\ket{1_{s,j}^{L}}=\sqrt2\sum_{n=1}^\infty
\bra{\tau_s n}U_\infty(T/2)\ket0\,\ket{s_j,n}.
\end{equation}
The logical vacuum \(\ket{0^L}\) for each arm is the down-spin product state; the above expression denotes one excited arm with all others in their vacuum. With static real positive couplings, the excitation component is
\begin{equation}\label{eq:W}
 \ket{\chi}=\sum_{s,j}\frac{c_{s,j}}{\sqrt2J_0}
 \ket{0^L\cdots 1_{s,j}^{L}\cdots0^L}.
\end{equation}
Real negative signs may be absorbed into the local logical phases. The coefficients are normalized by Eq.~\eqref{eq:match}. For \(M=2K\) arms, equally divided between the phase groups, uniform hub bonds produce the logical \(W_M\) state (up to local phases), the multipartite single-excitation analogue of the three-qubit \(W\) state \cite{Dur00}. In the general case it is a weighted \(W\)-type state; each group's total excitation weight is constrained to \(1/2\). In particular, unequal group sizes do not generally permit a uniform \(W_M\) state under the matched protocol. This is arm-mode entanglement, not a claim of a \(W\) state of the first physical spins alone.

For arbitrary input amplitudes, the ideal dynamics implements the encoding
\begin{equation}
 \alpha\ket{\mathrm{vac}}+\beta\ket0
 \ \longrightarrow\ \alpha\ket{\mathrm{vac}}+\beta\ket{\chi}
 \ \longrightarrow\ \alpha\ket{\mathrm{vac}}+\beta\ket0.
\end{equation}
No copies of the unknown input are created, and no intermediate measurement is required. The encoding is distributed across arms and the decoder is the second half of the prescribed drive. For finite arms, imperfect recovery is quantified by Sections~\ref{sec:finite}, \ref{sec:disorder}, and \ref{sec:time} and Eq.~\eqref{eq:avg}. Exact collective calibration preserves hub retrieval even if the emitted logical weights vary; it does not guarantee preparation of a predetermined \(W\) state under uncalibrated individual weights. This distinction is relevant when a network is intended for state distribution as well as local recovery.

\section{Conclusions}\label{sec:concl}

We have established a phase-engineering protocol for coherent stroboscopic recovery in extended-star continuous-time quantum walks. Oppositely directed modulations produce a signed Wannier--Stark gradient, and matching the Euclidean norms of the two hub coupling vectors yields an exact invariant bright chain. The mapping applies to arbitrary static real central couplings and all finite arm lengths under the stated internal-identity assumptions. In the infinite-arm-length limit the propagator in the bright sector is the identity at each period, recovering the phase as well as the probability of a qubit encoded at the hub.

For finite arms, the characteristic Bloch front controls the onset of high one-period hub return probabilities. Spectral deviations nevertheless accumulate coherently over many periods, for which we derived a general infidelity bound. Relative coupling disorder changes only two effective bonds. The distinction between vanishing norm fluctuations and nonvanishing systematic shifts explains why the observed inverse-arm-number scaling crosses over to a residual infidelity. Collective calibration restores the ideal reduced Hamiltonian exactly, while statistical normalization eliminates the bias asymptotically. The independently controllable arm weights additionally enable coherent allocation of the excitation and a logical single-excitation multipartite encoding that revives at the hub. These properties constitute a route to the design of controlled quantum-network junctions rather than a universal memory or error-correction scheme. Extensions to unequal arm Hamiltonians, phase noise, environmental effects and multiple excitations remain natural directions for future work.

\section*{Statements and Declarations}

\subsection*{Funding} 
This work was supported by the National Institute of Science and Technology for Applied Quantum Computing (INCT-CQA) under Process No. \mbox{408884/2024-0}. R. Vieira has received research support from Funda\c{c}\~ao de Amparo \`a Pesquisa e Inova\c{c}\~ao do Estado de Santa Catarina (FAPESC), Edital 25/2025.

\subsection*{Competing interests}
The authors declare no competing interests.

\subsection*{Author contributions}
P.G.M.D. and R.V. performed the analytical and numerical investigation. E.P.M.A. supervised the study and contributed to the conceptual development and analysis. All authors contributed to the preparation and revision of the manuscript and approved its final version.

\subsection*{Data and code availability}
The numerical data and computational codes supporting the findings of this study are available from the corresponding author upon reasonable request.

\appendix
\section{Numerical details and checks}\label{app:num}
We use units \(J_0=\hbar=1\), so \(q\) is the dimensionless angular frequency and \(t/T\) is the reduced time. The rotating-frame Hamiltonians are real symmetric matrices. We compute the propagator via diagonalization, using Eq.~\eqref{eq:labU} or its star analogue when laboratory-frame phases affect an overlap (e.g., the Gaussian input in Fig.~\ref{fig:chain}). For localized inputs the diagonal gauge changes at most an overall phase in the return amplitude. The hub amplitude is directly obtained as a spectral sum. Full-star diagonalization and the reduced chain were compared for norm-matched stars with \((M_x,M_y)=(1,1),(2,1),(3,2),(5,5)\) at \(N=40\), \(q=0.5\); the maximum absolute difference of the hub amplitudes over \(0\le t/T\le3\) is less than \(10^{-10}\). We also tested arbitrary nonuniform couplings \(c_x/J_0=(0.6,0.9,0.3)\), \(c_y/J_0=(0.5,1.2)\), and their norm-matched counterparts at \(N=12\), \(q=0.6\); the full and reduced amplitudes agree within \(10^{-10}\). A separate direct integration of the time-dependent laboratory Hamiltonian for a nonuniform star (\(N=5\), \(q=0.8\), \(c_x/J_0=(0.6,0.8)\), \(c_y/J_0=(0.5,0.4,0.7)\)) confirms the rotating-frame solution, with a maximum componentwise amplitude difference below \(2\times10^{-11}\) over 41 sampled times in \(0\le t\le T\).

Figure~\ref{fig:size}(a) uses 500 equally spaced points spanning \(0.01\le q\le0.8\). For Fig.~\ref{fig:size}(b) the last threshold crossing is bracketed on a mesh of 241 points in \(2.4\le Nq\le12\) and refined by a root finder. The scan is a numerical estimate, not proof of a global minimum. Figure~\ref{fig:orientation}(a) uses 351 logarithmically spaced frequencies over \(0.2\le q\le20\). For disorder sampling we use independent relative errors across arms and groups, holding them fixed during a trajectory. For the additional arm-length check at \(q=0.6\), we sampled 200 independent sets of six uniform random numbers on \([0,1]\) using NumPy's default random generator with seed 20261223, scaled by each \(\eta\) and reused them for every \(N=10,15,\ldots,50\). This isolates the variation with length from sampling noise. For each value of \(K\) and each disorder distribution in Fig.~\ref{fig:disorder}, we generated 300 independent realizations of the random variables \(u_{s,j}\), uniformly distributed over \([0,1]\) or \([-1,1]\). The same realizations were reused for all values of \(\eta\), with \(\eta_{s,j}=\eta u_{s,j}\). This common-random-number sampling strategy reduces statistical fluctuations between consecutive disorder strengths without altering the marginal disorder distribution at any fixed value of \(\eta\). Figure~\ref{fig:comp} uses 400 realizations for each \(K\), independent across \(K\), and common realizations across the two stochastic normalization strategies. Error bars give sample standard deviations divided by the square root of the number of realizations. Exact normalization and both deterministic limits are evaluated directly from the reduced chain, without sampling. The perturbative coefficients in Eq.~\eqref{eq:bessel_covariance} were evaluated by truncating the Wannier--Stark spectral sums to $|m|\leq 100$. Convergence with respect to the spectral cutoff was verified independently, ensuring that the reported coefficients are insensitive to the truncation within the quoted numerical precision. The distributed state results in Fig.~\ref{fig:protocol} use analytical Bessel amplitudes. The numerical results can be reproduced by diagonalizing the effective Hamiltonians using the stated parameters; sample averages may differ slightly between independent pseudorandom realizations.

For the long-time recovery analysis in Fig.~\ref{fig:long}(b), the infidelity was evaluated using the identity
\begin{equation}\label{eq:stable_infidelity}
1-F(mT)=\sum_\nu w_\nu\left|e^{-im\phi_\nu}-a_0(mT)\right|^2,
\end{equation}
where the normalized spectral weights $w_\nu$ and the return amplitude $a_0(mT)$ are defined in Sec.~\ref{sec:time}. This expression is mathematically equivalent to Eq.~\eqref{eq:dphase}, but requires only a single spectral sum. It avoids the subtractive cancellation associated with evaluating $1-F(mT)$ directly when $F(mT)$ is extremely close to unity, thereby improving the numerical evaluation of small infidelities. The diagonalization was performed using machine-precision arithmetic, and the resulting infidelities were restricted to the physical interval $[0,1]$. A lower cutoff of $10^{-15}$ was applied exclusively for logarithmic visualization.

The main numerical results reported in this work were independently cross-checked using Wolfram Mathematica and Python, yielding consistent results within the numerical accuracy of the respective implementations. ChatGPT (OpenAI) was used to assist in manuscript revision and in the development of auxiliary numerical validation routines. All resulting material was reviewed and validated by the authors, who take full responsibility for the scientific content and conclusions of the manuscript.

\end{document}